\documentclass[11pt,a4paper]{article}
\usepackage[T1]{fontenc}
\usepackage[utf8]{inputenc}
\usepackage{lmodern}
\usepackage[margin=25mm]{geometry}
\usepackage{microtype}
\usepackage{amsmath,amssymb,bm}
\usepackage{graphicx}
\usepackage{booktabs,tabularx,array}
\usepackage{enumitem}
\usepackage{xcolor}
\usepackage[numbers,square,sort&compress]{natbib}
\usepackage{url}
\usepackage[colorlinks=true,linkcolor=black,citecolor=blue,urlcolor=blue]{hyperref}
\usepackage{fancyhdr}
\usepackage{caption}
\usepackage{needspace}
\usepackage{float}
\AddToHook{cmd/subsection/before}{\Needspace{7\baselineskip}}
\AddToHook{cmd/subsubsection/before}{\Needspace{6\baselineskip}}
\AddToHook{cmd/section/before}{\Needspace{9\baselineskip}}
\setlist{nosep,leftmargin=*}
\newcommand{\tanuki}{Tanuki}
\newcommand{\dd}{\,\mathrm{d}}
\newcommand{\vect}[1]{\bm{#1}}
\hypersetup{pdftitle={A finite-discrete element framework for sea-ice fragmentation and floe dynamics},
  pdfsubject={Regional sea-ice modelling},
  pdfauthor={Ado Farsi; Dario Picozzi; Michel Tsamados}}
\title{A finite--discrete element framework for sea-ice fragmentation and floe dynamics}
\author{%
  \normalsize Ado Farsi\textsuperscript{1,2,3,*},
  Dario Picozzi\textsuperscript{3,4}, and
  Michel Tsamados\textsuperscript{2}\\[0.6em]
  \begin{minipage}{0.96\textwidth}
  \centering\small
  \textsuperscript{1}Department of Mathematics, Imperial College London, London, UK\\
  \textsuperscript{2}Department of Earth Sciences, University College London, London, UK\\
  \textsuperscript{3}Tanuki Technologies, London, UK\\
  \textsuperscript{4}Department of Physics and Astronomy, University College London, London, UK\\[0.4em]
  \textsuperscript{*}Corresponding author:
  \href{mailto:ado.farsi@tanuki.ai}{ado.farsi@tanuki.ai}
  \end{minipage}}
\date{}

\begin{document}
\maketitle
\begin{abstract}
Sea-ice arches regulate transport through Arctic gateways, and their collapse
couples deformation of an intact cover to fracture and the motion of
interacting floes. We present Tanuki, a combined finite--discrete element
framework for sea-ice fragmentation and floe dynamics, in the first
regional-scale application of this approach to ice-arch collapse and
subsequent floe motion. Deformable
ice bodies exchange loads through cohesive interfaces, frictional contacts
and breakable coastal attachments; contact laws describe resistance to
rafting and ridging. Controlled channel experiments examine thickness-dependent
fracture and motion. A reconstruction of the 2003 Nares Strait
breakout follows six days of historical wind and current forcing, including
tidal currents, from a satellite-derived initial cover. Daily imagery supplies
a comparison of arch integrity and subsequent fragment motion. The framework
connects regional stress redistribution, loss of coastal restraint and
post-fracture transport within one mechanical description.

\end{abstract}

\phantomsection\label{sec:introduction}
Sea-ice motion reflects the balance between wind and ocean forcing, internal
stress and boundary restraint. Continuum rheologies describe the mechanical
response of an ice cover at scales larger than individual floes, from the
viscous--plastic representation used in Arctic dynamic--thermodynamic models
to formulations that resolve anisotropy and brittle deformation
\citep{Hibler1979,Feltham2008,Lepparanta2011,Olason2022}. Deformation and fracture span
a wide range of scales \citep{Weiss2013}; cracks and floe contacts below
the resolved scale must enter through constitutive or subgrid descriptions.
Following the emergence of individual fragments and their changing contacts
therefore presents a distinct modelling challenge.

Ice arches can block sea-ice flow through narrow Arctic straits and help
stabilize landfast ice adjoining open water \citep{Olason2012}.
Their collapse releases an initially connected cover into fragments whose
collisions, coastal interactions and intermittent jamming govern subsequent
transport. Nares Strait, between Ellesmere Island and Greenland, is a natural
setting for studying this transition. Changes in the persistence of its
arches have been associated with increased Arctic ice export
\citep{Kirillov2021,Moore2021}. A mechanical model of breakup must therefore
connect the loss of load-bearing continuity to the evolving motion of the
broken cover.

Continuum models established the importance of thickness, cohesion and
coastal geometry. Elastic--viscous--plastic simulations reproduced arch
formation, detachment and restabilisation under changing winds
\citep{Dumont2009}; coupled ocean--ice simulations examined seasonal opening
and winter breakdown using evolving atmospheric and thermal conditions
\citep{Rasmussen2010}. Analytical studies related blockage to confinement,
ice compactness, thickness and applied stresses
\citep{Rallabandi2017a,Rallabandi2017b}. Maxwell elasto-brittle simulations
subsequently represented damage, coastal detachment and collapse in idealized
channels and Nares Strait geometry \citep{Dansereau2017,Plante2020}.
Subsequent work examined how damage treatment and material heterogeneity
shape fracture localization \citep{Plante2021,Bourgett2025}.

Discrete approaches provide an explicit description of broken ice and its
contacts. Bonded-particle models combine fracture with atmospheric and
oceanic forcing \citep{Herman2016}. In a particularly relevant regional
experiment, \citet{West2022} initialized a bonded discrete-element model from
the Nares Strait ice extent on 28 June 2003. Their 72-h experiment used a
resting ocean and a synthetic wind ramp, increasing to approximately
22~m\,s$^{-1}$ during the first 24 h and then remaining constant.
It demonstrated coastal detachment, arch-like fracture and export under
this prescribed loading. HiDEM simulations have examined fragmentation, ridging and drift,
and idealized bridge formation and collapse
\citep{Astrom2024,AstromPolojarvi2024}. Material-point and bonded-particle
studies further explore breakup in regional or canonical geometries
\citep{Gribanov2025,Arlen2026}. After fragmentation, friction, cohesion and
floe-size distributions influence blockage \citep{Damsgaard2018}; evolving-floe
models demonstrate intermittent transport and island-anchored jams in Nares
Strait \citep{Manucharyan2022,Montemuro2025}.

These approaches address complementary parts of the intact-to-fragmented
transition. Combined finite--discrete element modelling (FDEM) offers a way
to retain deformability within each body while allowing fractures to create
new contact surfaces. Earlier three-dimensional finite--discrete element
work examined engineering-scale sea-ice sheet fracture, penetration and
interaction with structures \citep{Lilja2021}. Regional arch collapse requires the method to
represent stress redistribution across a confined ice cover and the
subsequent transport of its fragments over hundreds of kilometres.

We introduce \tanuki{}, the first regional-scale, plan-view application of
FDEM to sea-ice mechanics, following a continuous cover through arch collapse
into interacting floes. Finite elements resolve deformation and stress within
the ice; cohesive interfaces create new fracture surfaces; and discrete
contacts transmit compressive and frictional forces between the resulting
bodies. Breakable attachments connect the cover to a fixed one-dimensional
shoreline. These mechanisms act on the same evolving ice discretization,
so that fracture changes the load paths and contact network without requiring
a separately prescribed fragmented state. Contact resistance and work laws
represent the effects of unresolved rafting and ridge building on horizontal
motion. The framework thereby connects regional stress redistribution and
coastal detachment to the subsequent dynamics of individual floes.

We examine this regional modelling capability in two experiments. A
controlled constricted channel isolates the effect of ice thickness under
a prescribed 72-h wind-loading sequence. A separate, satellite-initialized
reconstruction of the 2003 Nares Strait breakout spans six continuous days,
from 28 June to 4 July,
under historical CARRA winds and GLORYS currents combined with Arc2kmTM tidal
predictions. Daily satellite imagery provides subsequent observations of
breakup and fragment motion. This regional reconstruction addresses the same
breakout event as \citet{West2022}, while extending the study from their
72-h synthetic-wind, resting-ocean experiment to six days of historical
wind and current forcing with an FDEM representation.

\section{Results}\label{sec:results}

\subsection{From connected cover to interacting floes}
\begin{figure}[htbp]
 \centering
 \includegraphics[width=\linewidth,page=1]{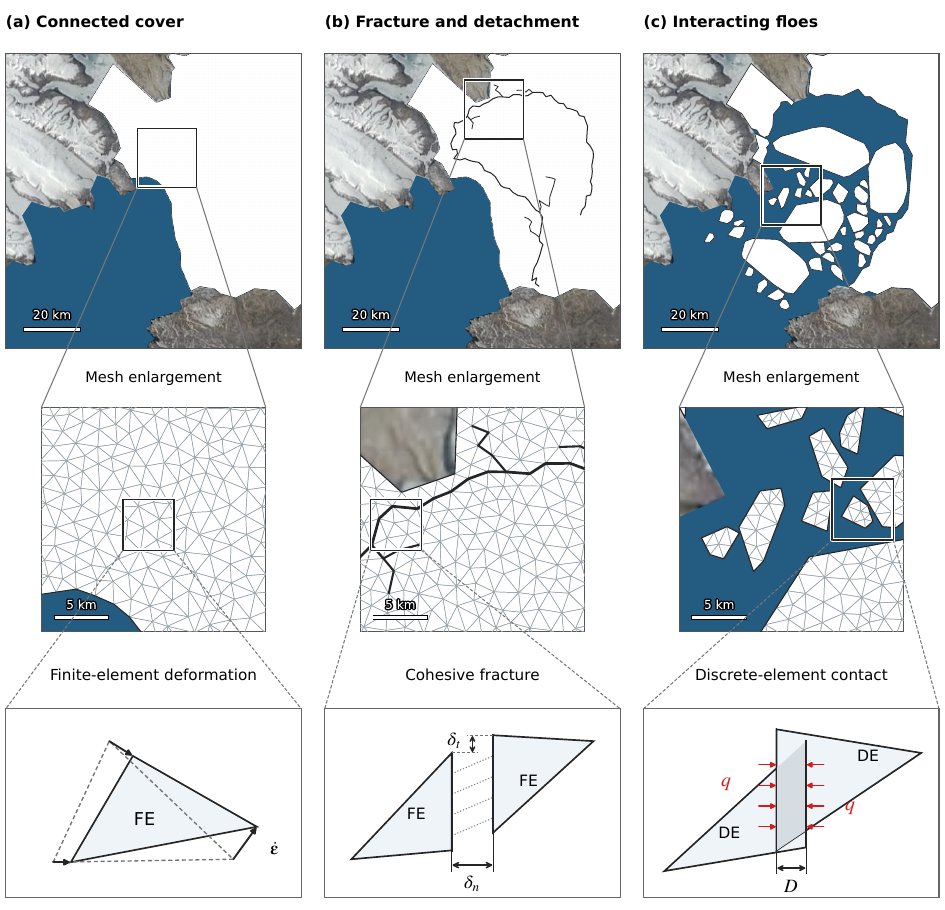}
 \caption{\textbf{Regional finite--discrete element representation of sea-ice breakup.}
 Columns show (a) connected cover, (b) fracture and coastal detachment,
 and (c) interacting floes in southern Nares Strait. Upper maps are
 simplified from simulated configurations, with white ice, blue water
 and satellite land imagery. Middle panels enlarge the mesh; black lines
 mark fractures and ice boundaries, and grey lines show element edges.
 Lower schematics illustrate finite-element (FE) deformation and strain
 rate $\dot{\vect\varepsilon}$, cohesive opening $\delta_n$ and sliding
 $\delta_t$, and discrete-element (DE) contact with distributed force per
 contact length $q$ and relative closure $D$. In (a), arrows connect the
 dashed reference triangle to its solid deformed configuration. Lower-panel
 deformation and separation are exaggerated for clarity.
 Imagery: NASA EOSDIS GIBS.}
 \label{fig:framework}
\end{figure}

The regional representation distinguishes the deformable ice, its interfaces
and the fixed shoreline. Finite elements carry the ice mass and bulk stress.
Cohesive interfaces transmit tensile and shear loads until damage reduces
their capacity; after separation, the resulting boundaries can exchange
compressive and frictional forces. Selected parts of the initial ice edge are
attached to a one-dimensional coastal mesh. Failure of those attachments
releases ice without removing the shoreline as a subsequent contact boundary.
Newly formed floes retain the mass, deformation and velocity of their
constituent elements: fracture changes connectivity and load paths within
the evolving cover (Fig.~\ref{fig:framework}).

Contact laws relate horizontal closure and the work required for edge
compression, rafting and ridge building to the force opposing convergence
(Supplementary Fig.~\ref{fig:vertical-redistribution}). Seabed support and
basal friction can also resist the motion of ice grounded in shallow water;
grounding is not activated in the experiments shown.
The accompanying fracture and coastal schematics are provided in Extended
Data Figs.~\ref{fig:fracture-laws}--\ref{fig:basal-support}.

\subsection{Thickness, fragmentation and transport in a constricted channel}
The controlled experiment starts from an attached ice sheet in a 240-km
channel with a 40-km throat (Extended Data Fig.~\ref{fig:channel-setup}).
A spatially uniform southward wind increases to 20~m\,s$^{-1}$ over 36 h
and remains constant for a further 36 h. The three cases have uniform
initial thicknesses of 1, 2 and 3 m and otherwise share their geometry,
loading and material inputs. Water drag resists ice motion in a resting ocean.

\begin{figure}[p]
 \centering
 \includegraphics[width=\linewidth,page=2]{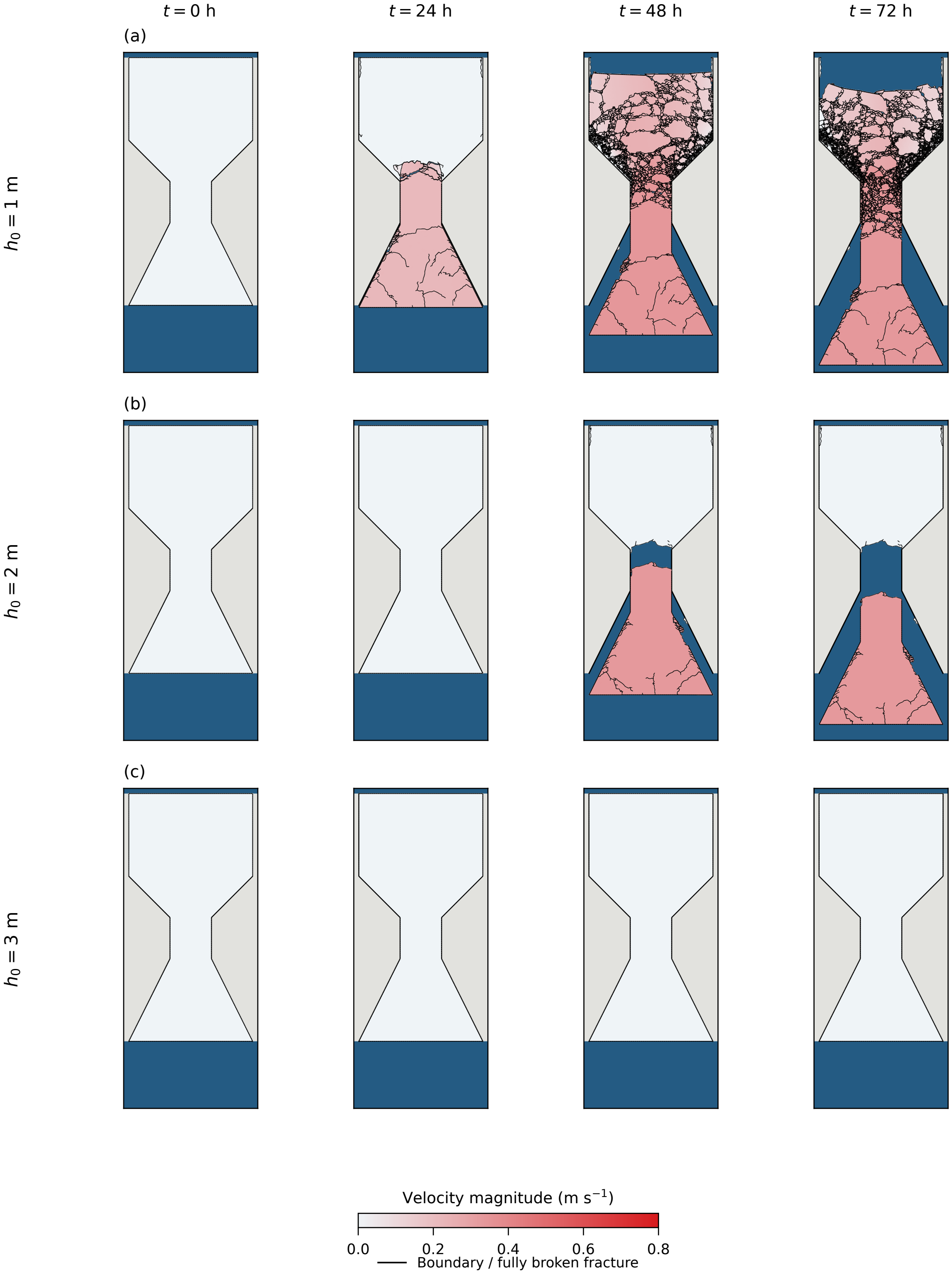}
 \caption{\textbf{Thickness-dependent fragmentation and motion in a constricted channel.}
 Rows show initial ice thicknesses of (a) 1 m, (b) 2 m and (c) 3 m;
 columns show nominal times of 0, 24, 48 and 72 h. Ice colour indicates
 velocity magnitude. Black lines mark original boundaries and fully broken
 fractures, whether open or closed.
 Dark blue denotes open water.}
 \label{fig:channel-snapshots}
\end{figure}

The sequence distinguishes fragmentation from bulk motion
(Fig.~\ref{fig:channel-snapshots}). The 1-m cover develops extensive
fragmentation upstream of the channel throat and sustained southward movement.
The 2-m case retains a bank-attached arch upstream of the throat,
while ice downstream detaches and moves southward. The 3-m cover remains
connected and nearly stationary throughout the displayed interval.

\begin{figure}[p]
 \centering
 \includegraphics[width=\linewidth,page=3]{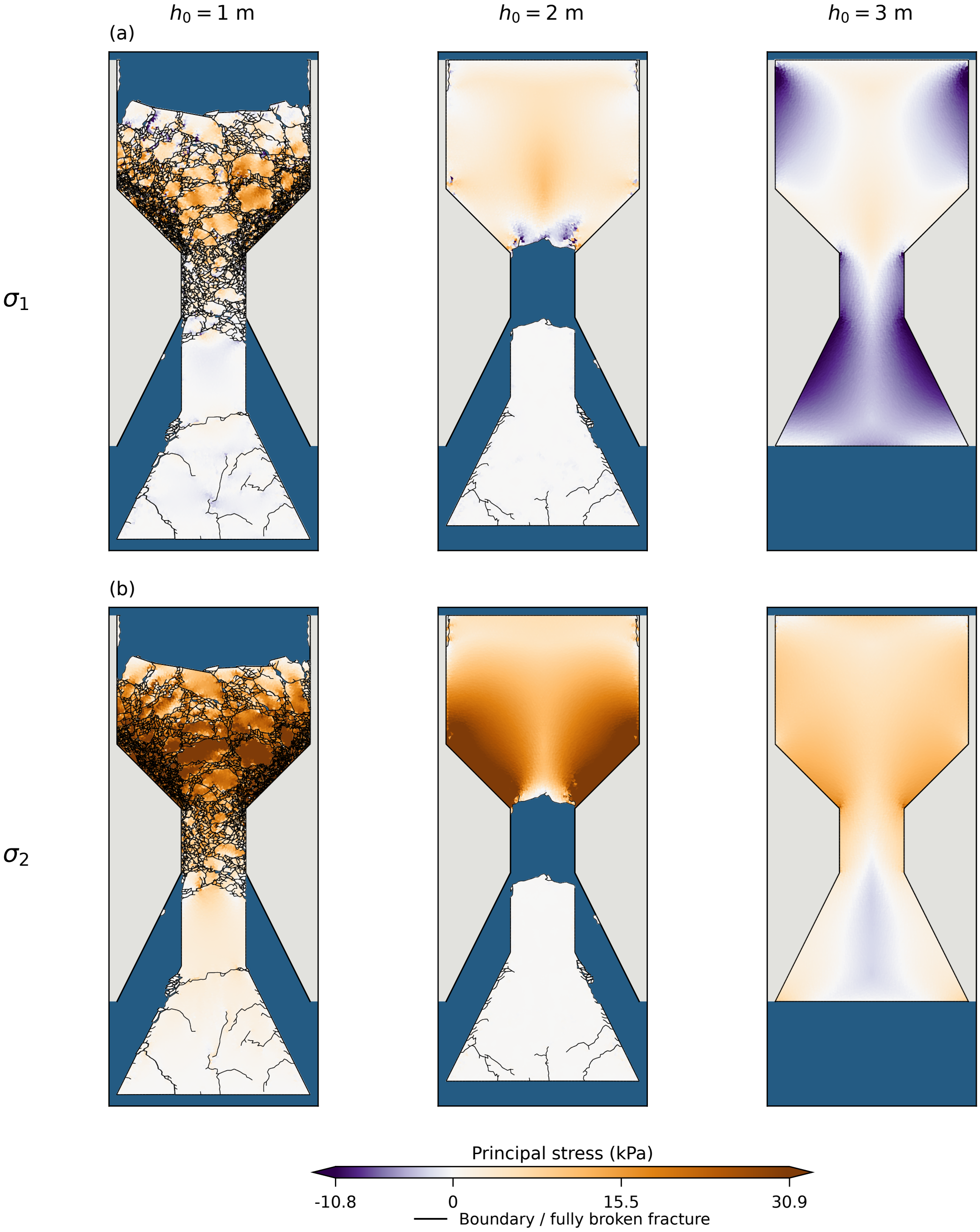}
 \caption{\textbf{Thickness-dependent principal stresses in the channel.}
 Principal elastic Cauchy stresses for the experiments in Fig.~\ref{fig:channel-snapshots}
 at 72 h: (a) $\sigma_1$ and (b) $\sigma_2$, for initial thicknesses of
 1, 2 and 3 m from left to right. Compression is positive and
 $\sigma_1\leq\sigma_2$, following Extended Data Fig.~\ref{fig:fracture-laws}.
 Purple denotes tension and orange denotes compression, with white at zero.
 All six panels share a linear colour bar based on the displayed runs,
 bounded by the tensile cutoff
 $-\sigma_t=-10.8$ kPa and the unconfined Mohr--Coulomb compression reference
 $\sigma_c=2c_0\cos\phi/(1-\sin\phi)\simeq30.9$ kPa. Triangular extensions mark saturated
 colours beyond these references. Stresses are recovered from full-precision
 final states using the plane-stress constitutive law.
 Black lines mark original boundaries and fully broken fractures, whether
 open or closed, as in Fig.~\ref{fig:channel-snapshots}.}
 \label{fig:channel-stress}
\end{figure}

The principal elastic Cauchy stresses at 72 h distinguish the resulting
load-bearing configurations (Fig.~\ref{fig:channel-stress}). Compression is
positive, with $\sigma_1\leq\sigma_2$, and all panels share a
strength-referenced colour bar. The fragmented 1-m cover carries a spatially
heterogeneous stress field. In the 2-m case, compression concentrates
upstream of the retained arch, while much of the detached downstream ice
has relaxed towards low stress. The connected 3-m cover supports compression
upstream and tensile $\sigma_1$ regions along the flanks and downstream
of the throat. In the 1-m case, orientation bars at 48 and 72 h show how
the local axes of the more compressive principal stress change during
fragment motion (Extended Data Fig.~\ref{fig:channel-stress-evolution}).

Mass-weighted displacement measures bulk transport, while fragment-size
distributions describe the changing connectivity
(Extended Data Fig.~\ref{fig:channel-histories}). The area-weighted cumulative
distribution identifies where the ice area resides; a number-weighted
differential distribution reveals the relative abundance of fragment sizes.
Both use connected components after removing fully broken interfaces;
partly softened interfaces retain their connections. The statistics include
coast-attached remnants as well as mobile fragments.

\subsection{A six-day reconstruction under historical forcing}
The regional experiment begins with the southern Nares Strait ice front
observed on 28 June 2003. The mesh contains 19,020 triangles and initially
covers 28,813~km$^2$ (Extended Data Fig.~\ref{fig:domain}). Its six-day forcing
record ends on 4 July and combines CARRA-West winds with GLORYS12V1
near-surface currents and Arc2kmTM tidal predictions. Domain averages and
spatial ranges retain the eastward and northward components of both fields
(Extended Data Fig.~\ref{fig:nares-wind}). Before this record begins, a
one-hour mechanical startup increases wind and current velocities from zero
to their first recorded values while holding the environmental time fixed;
the subsequent 144 h use the evolving historical forcing.

We assess the combined ocean-current forcing against independent shipboard
acoustic Doppler current profiler (ADCP) measurements. Across 579
quality-screened Healy profiles from Kennedy Channel on
4--6 August 2003, the combined current has a centred vector correlation of
0.81 and a horizontal current-vector root-mean-square error of 0.110~m\,s$^{-1}$
(Extended Data Fig.~\ref{fig:nares-current-validation}). The corresponding
horizontal current-vector error for GLORYS background currents alone is
0.199~m\,s$^{-1}$. No phase, amplitude or directional
adjustment is fitted to these observations. This comparison supports the
adopted tidal construction at the sampled locations and depths.

\begin{figure}[p]
 \centering
 \includegraphics[width=\linewidth,page=4]{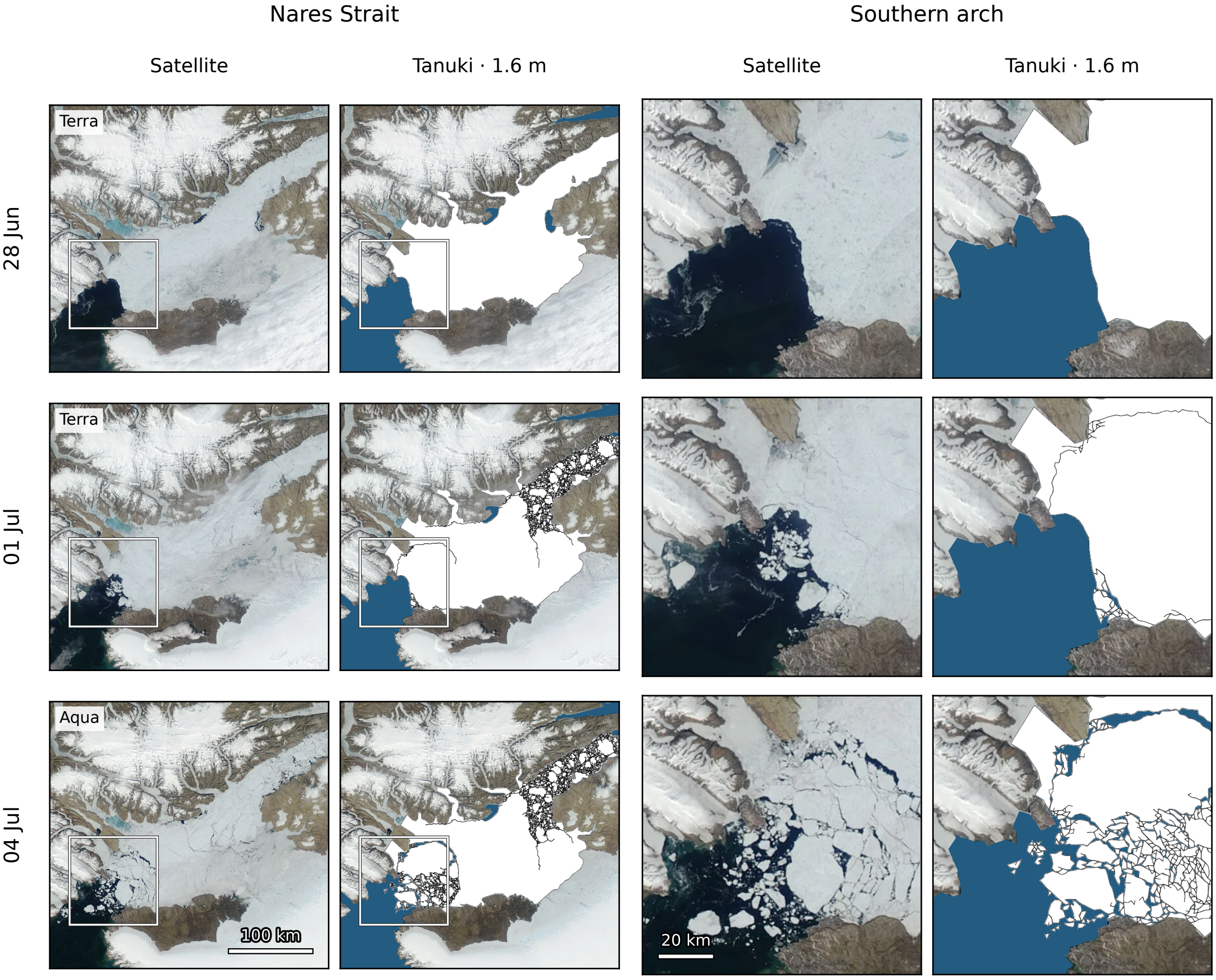}
 \caption{\textbf{Six-day evolution of the 2003 Nares Strait breakup.}
 Rows show 28 June, 1 July and 4 July 2003. Columns pair MODIS imagery
 and the 1.6-m simulation in a common regional view, followed by the
 same pair within the outlined 110-km square. The satellite is labelled
 for each date. The first row shows the prescribed pre-startup geometry;
 later states are paired at nominal 19:15 UTC because daily composites
 have no single acquisition time. White denotes simulated ice and blue
 water. Black marks original boundaries and fully broken fractures,
 whether open or closed. The corresponding satellite
 image supplies land and outside-domain context. Scale bars: 100 km
 (regional view) and 20 km (arch view). The complete daily sequence is in Extended
 Data Figs.~\ref{fig:nares-comparison-early} and~\ref{fig:nares-comparison-late}.
 Imagery: NASA EOSDIS GIBS.}
 \label{fig:nares-selected}
\end{figure}

Figure~\ref{fig:nares-selected} pairs the initial, three-day and six-day states
of the 1.6-m trajectory with daily MODIS imagery. Each row shows
the regional crop and a common square arch view. White ice and fracture
surfaces use actual deformed locations. The model follows southern
detachment, fragmentation and southward motion. On 1 July the imagery shows separated ice
where the simulated southern cover remains largely connected. The model
develops extensive breakup by 2 July and further fragment motion through
4 July, while a larger connected upstream body persists. The complete
daily comparison, including cloud-obscured dates, is retained in Extended
Data Figs.~\ref{fig:nares-comparison-early} and~\ref{fig:nares-comparison-late}.

\clearpage
\section{Discussion}\label{sec:discussion}

Regional FDEM follows deformation, fracture and transport through explicitly
evolving ice boundaries. Before fracture, a connected cover can
redistribute loads through internal stress and coastal attachments. After
fracture, resistance depends on the contacts that remain or form between
moving bodies and the coast. Resolving deformation within those bodies
provides information about local stress redistribution as well as their
translation and rotation. The regional application extends this description
to the sustained evolution of the broken cover following arch failure.

The framework brings together capabilities developed in complementary
sea-ice modelling approaches. Brittle continuum models reproduce damage
localization, coastal detachment and arch collapse
\citep{Dansereau2017,Plante2020}. Tanuki represents these processes through
bulk plane-stress elasticity and damage on explicit cohesive interfaces,
rather than adopting a brittle continuum rheology. Bonded discrete-element models provide a
close precedent for the transition from a connected Nares Strait cover to
mobile fragments \citep{West2022}. Evolving-floe models describe subsequent
transport and recurrent jamming \citep{Manucharyan2022,Montemuro2025}.
FDEM combines deformation within each ice body with explicit fracture and
contact, retaining the same material representation through the transition
from a continuous cover to mobile floes.

The controlled channel experiments vary initial thickness while holding
geometry, material properties and forcing fixed. The 1-m cover
fragments and moves through the 40-km channel throat; the 2-m cover retains an
upstream arch while downstream ice detaches; and the 3-m cover remains
connected. The stress fields and fragment distributions relate these
responses to deformation within the ice and changes in its connectivity.
Thickness therefore affects both the resistance of the arch and the
subsequent distribution of moving ice.

The Nares Strait reconstruction carries this description into a realistic
coastal geometry over six days of historical wind and current forcing,
including tides. Starting from the satellite-derived ice extent, the model
produces southern detachment, progressive fragmentation and southward
floe motion. The daily image sequence provides a common observational
reference for this evolving regional response.

Extending regional FDEM to longer timescales raises coupled physical
challenges. Thermal growth and melt must interact with fracture, the healing
of contacts and recovery of load-bearing connectivity. The present rafting
and ridging laws account for resistance, work and redistributed ice volume;
coupling these processes to evolving ridge geometry and thermodynamics would
connect mechanical reorganization to subsequent strength and melt.
The transition from mobile fragments to persistent, load-bearing jams is
another central problem, requiring contact-network evolution and stress
transmission to be examined together. Established dynamic--thermodynamic
models such as CICE, neXtSIM and NEMO-SI$^3$ provide a broader context for
these couplings \citep{Lemieux2024,Olason2026,SI3Manual2023}.

This first regional application of FDEM demonstrates that deformation of a
continuous ice cover, its fragmentation and the dynamics of the resulting
floes can be simulated within one mechanical framework under realistic
environmental forcing. Following the same ice through all three stages
connects the stress and coastal restraint sustaining an arch to the
collisions, rearrangement and transport after its failure. The channel and
six-day Nares Strait experiments establish a basis for investigating how
ice properties, initial connectivity and coastal geometry regulate export
through Arctic gateways.

\clearpage
\section{Methods}\label{sec:physics}

\subsection{Scope and representation of the ice cover}
The model represents the ice as a two-dimensional deformable cover that can
fracture into separately moving bodies. The local thickness weights inertia,
in-plane stiffness and strength resultants, and fracture work. Resolved gaps
between ice bodies represent open water explicitly. Standard continuum
sea-ice models, such as CICE, neXtSIM and NEMO-SI$^3$, instead evolve an ice-concentration
field to describe the ice-covered fraction within each grid cell or element
\citep{Lemieux2024,Rampal2016,SI3Manual2023}. The present representation uses the geometry
of the ice bodies and gaps without an additional prognostic subgrid
concentration field. Stationary land acts through a fixed shoreline with
compressive contact, friction and prescribed breakable attachments.
Optional bathymetric grounding supplies basal resistance where ice rests on
shallow bathymetry
(\nameref{sec:coastal}).

Although thermodynamic coupling can be incorporated into the framework,
growth, melt and healing are omitted from the present examples on the
assumption that thermodynamic effects are secondary to mechanical processes
over the simulated timescales of a few days. Thermal processes contribute
to the preceding evolution of the arch \citep{Rasmussen2010,Kirillov2022}.
Atmospheric and oceanic forcing drive ice motion.
Out-of-plane effects, including rafting and ridging, enter the plan-view
model through physical laws for initiation, process resistance and work,
together with volume measures of stacked ice and ridge material
(\nameref{sec:redistribution}).

\subsection{Momentum balance and environmental forcing}
For the bulk sea ice, the depth-integrated momentum balance is
\begin{equation}
 m_A\frac{D\vect v}{Dt}
 =\nabla\!\cdot(h\vect\sigma)+\vect\tau_a+\vect\tau_w+\vect\tau_b
 -m_A f\vect k\times\vect v-m_A g\nabla\eta,
 \label{eq:momentum}
\end{equation}
where $m_A$ is ice mass per current horizontal area, $h=h(\vect x,t)$ is
the current elastic thickness, and $\vect v$ is ice
velocity, $\vect\sigma$ is the in-plane Cauchy stress tensor (Pa),
$f=2\Omega\sin\varphi$ is the Coriolis parameter, and $\eta$ is sea-surface
elevation. The basal traction $\vect\tau_b$ acts on bathymetrically grounded
ice when that physical option is enabled and is zero elsewhere
(\nameref{sec:coastal-grounding}). Cohesive and ice--ice contact tractions
supply boundary forces on cracks and interacting bodies; shoreline contact
and coast attachments supply external boundary reactions
(\nameref{sec:shoreline}). All terms in Eq.~\eqref{eq:momentum} have units of
pressure (Pa).
For reference ice density $\rho_i$, assigned initial thickness $h_0$ and
in-plane area ratio $J$, conservation of element mass gives
$m_A=\rho_i h_0/J$. The initial mass is $\rho_i h_0 A_{e0}$ for reference
element area $A_{e0}$. Elastic thickness relaxation is distinguished from
the assigned thickness used by the reduced fracture and contact laws below.

We write the thickness-integrated in-plane stress resultant as
$h\vect\sigma$ (N\,m$^{-1}$), retaining the explicit thickness factor in the
momentum balance \citep{Rampal2016,Dansereau2017,Olason2026}.
The membrane representation assumes stress uniform through the ice thickness,
so that
\begin{equation}
 \int_{z_-}^{z_+}\vect\sigma\,\dd z=h\vect\sigma,
 \label{eq:stress-resultant}
\end{equation}
where $z_-$ and $z_+$ are the lower and upper ice surfaces,
and $h=z_+-z_-$. Thickness remains inside the divergence in
Eq.~\eqref{eq:momentum} because it can vary spatially. The Cauchy stress
and its resultant are tension positive; the plotted principal stresses use
the compression-positive convention defined below. Material strengths and
principal stresses have units Pa.

The prescribed air and ocean drag amplitudes are quadratic in relative velocity:
\begin{equation}
 \vect\tau_j^0=\rho_j C_j\lvert\vect U_j-\vect v\rvert
 \vect R(\theta_j)(\vect U_j-\vect v),\qquad j\in\{a,w\}.
 \label{eq:drag}
\end{equation}
Here $\vect U_a$ is the 10-m wind, $\vect U_w$ is the surface current,
$C_a$ and $C_w$ are drag coefficients, and $\vect R(\theta_j)$ applies the
turning angle $\theta_j$, positive counterclockwise. Forcing is evaluated at
the moving ice locations. In these experiments the prescribed loads
$\vect\tau_j^0$ are integrated over reference element area; their spatial
counterparts in Eq.~\eqref{eq:momentum} are $\vect\tau_j=\vect\tau_j^0/J$.
Parameter values and forcing settings are specified
in \nameref{sec:design}. The simplified channel experiment instead
prescribes atmospheric stress from the wind velocity alone
(\nameref{sec:simplified-setup}).

\subsection{Membrane elasticity and stress recovery}
The ice thickness is much smaller than the horizontal dimensions of the
cover, motivating a depth-integrated representation. All four experiments
use a finite-strain plane-stress reduction of the same three-dimensional
isotropic elastic law. The transverse elastic stretch relaxes so that the
transverse elastic stress vanishes \citep{Ahmadi2025}.
The mechanical effects of out-of-plane bending and buoyancy are represented
separately in the floe-contact resistance laws governing the onset of vertical
motion and the transition to rafting and ridging
(\nameref{sec:redistribution}).

Let $\vect F$ be the in-plane deformation gradient, $J=\det\vect F>0$,
$\vect B=\vect F\vect F^{\mathsf T}$, and $\vect D$ the symmetric spatial
velocity gradient. With transverse stretch $\lambda_\perp>0$, the volume
ratio is $J_3=J\lambda_\perp$ and the current elastic thickness is
$h=h_0\lambda_\perp$. The reference-volume elastic energy is
\begin{equation}
 W=\frac{\mu}{2}\left[\operatorname{tr}\vect B+\lambda_\perp^2-3
      -2\ln J_3\right]+\frac{\lambda}{2}(J_3-1)^2.
 \label{eq:elastic-energy}
\end{equation}
Here $\mu=E/[2(1+\nu)]$ and
$\lambda=E\nu/[(1+\nu)(1-2\nu)]$ are the three-dimensional Lam\'e
moduli (Pa). Zero transverse elastic traction requires
\begin{equation}
 (\mu+\lambda J^2)\lambda_\perp^2
       -\lambda J\lambda_\perp-\mu=0.
 \label{eq:plane-stress}
\end{equation}
The positive solution defines the in-plane elastic Cauchy stress. Including
the in-plane rate regularization, the stresses are
\begin{align}
 \vect\sigma_e&=\frac{\mu}{J_3}
              (\vect B-\lambda_\perp^2\vect I),\label{eq:elastic}\\
 \vect\sigma_v&=2\frac{\eta_h}{h}\vect D,\qquad
 \vect\sigma=\vect\sigma_e+\vect\sigma_v,
 \label{eq:viscous}
\end{align}
In the small-strain limit, the in-plane elastic strain
$\vect\varepsilon$ gives
\begin{equation}
 \vect\sigma_e\simeq2\mu\vect\varepsilon
       +\lambda_{\mathrm{ps}}\operatorname{tr}(\vect\varepsilon)\vect I,
 \qquad \lambda_{\mathrm{ps}}=\frac{2\mu\lambda}{\lambda+2\mu}
                         =\frac{E\nu}{1-\nu^2}.
 \label{eq:lame}
\end{equation}
The coefficient $\eta_h$ is the thickness-integrated rate-dissipation coefficient
(N\,s\,m$^{-1}$), so $\eta_h/h$ has units Pa\,s in the Cauchy-stress law.
The elastic and rate-dependent stresses $\vect\sigma_e$ and
$\vect\sigma_v$ have units Pa; their resultants $h\vect\sigma_e$ and
$h\vect\sigma_v$ have units N\,m$^{-1}$. The corresponding first Piola
membrane resultant in the reference configuration is
\begin{equation}
 \vect P_h=J(h_0\lambda_\perp\vect\sigma_e+2\eta_h\vect D)
                 \vect F^{-\mathsf T}.
 \label{eq:piola-resultant}
\end{equation}
Thus elastic thickness relaxation enters the bulk resultant; it is not a
thermodynamic or rafting-induced update of the assigned material thickness.
The reduced fracture and contact laws use the assigned thickness, neglecting
its small elastic correction; $h$ denotes that assigned thickness in those laws.

The rate-damping input $\delta_d=0.1$ is dimensionless. For reference
element area $A_{e0}$, its dimensional coefficient is
\begin{equation}
 \frac{\eta_h}{h_0}=\delta_d\sqrt{A_{e0}}\sqrt{\rho_i E},
 \label{eq:damping-scale}
\end{equation}
which has units Pa\,s and defines the mesh-dependent rate regularization.

Channel stress fields are recovered with Eq.~\eqref{eq:elastic}.
Bulk Cauchy stress is tensile positive in these equations; the displayed
principal stresses are the ordered eigenvalues of $-\vect\sigma_e$, so compression is
positive and $\sigma_1\leq\sigma_2$.
Thus $\sigma_1$ and $\sigma_2$ are principal elastic Cauchy stresses,
reported in kPa.

\subsection{Cohesive fracture and residual friction}
\label{sec:fracture}
Crack initiation is characterized by a tensile strength $\sigma_t$ and a
pressure-dependent shear strength. With compressive pressure $p\geq0$, the
Mohr--Coulomb strength relation is
\begin{equation}
 \tau_{\mathrm{peak}}=c_0+p\tan\phi,
 \label{eq:mc}
\end{equation}
where $c_0$ is cohesion and $\phi$ is an internal friction angle. Irreversible
cohesive degradation describes the loss of load-bearing capacity after
initiation. For pure opening and unconfined pure shear, respectively,
\begin{equation}
 G_I=\int t_n^{\mathrm{coh}}\dd\delta_n,\qquad
 G_{II}=\int t_t^{\mathrm{coh}}\dd\delta_t,
 \label{eq:fracturework}
\end{equation}
where $t^{\mathrm{coh}}$ denotes cohesive traction (Pa), $\delta$ denotes
separation (m), and $G_I,G_{II}$ are energies per newly formed crack area
(J\,m$^{-2}$). Under confinement, residual frictional work is distinct from
cohesive fracture work. The pure-mode traction--separation envelopes are
bilinear; mixed opening and shear share irreversible degradation.

For a through-thickness crack, the strength resultants and fracture work per
unit in-plane crack length scale as $h\sigma_t$, $hc_0$, $hG_I$ and $hG_{II}$.
A fully fractured closed interface can still transmit compressive and
frictional loads. Contact does not imply healing or renewed cohesion.

Extended Data Fig.~\ref{fig:fracture-laws} summarises the failure criterion and the
generic cohesive response in modes I and II. In the stress diagram,
$\sigma$ denotes normal stress positive in compression, and $c=c_0$.

Extended Data Fig.~\ref{fig:fracture-modes} illustrates opening, sliding and combined
loading in a $2\times2$-km square specimen with a 500-m initial crack extending
from the left edge along the horizontal midline. The lower edge is fixed and
the lateral edges are traction-free. At the upper edge, tension imposes
$u_y=Vt$ with horizontal displacement free; shear imposes $u_x=Vt$ and
$u_y=0$; and mixed loading imposes $u_x=u_y=Vt$, with
$V=0.05$~m\,s$^{-1}$. Crack growth is restricted to the midline to isolate
the response to these loading modes. The sequences show the resulting
opening and relative sliding, with speed represented on a common colour scale.

These illustrative examples use small-strain plane-stress elasticity with
$E=0.5$~GPa, $\nu=0.3$, $\rho_i=900$~kg\,m$^{-3}$,
$\sigma_t=80$~kPa, $c_0=40$~kPa, $\phi=26^\circ$,
$G_I=30$~J\,m$^{-2}$ and $G_{II}=150$~J\,m$^{-2}$.
They use a 125-m mesh spacing, a 0.05-s timestep and mass-proportional damping
with coefficient 1.5~s$^{-1}$.

\subsection{Ice--ice contact interactions}
\label{sec:redistribution}
Contacts between ice bodies transmit compression and resist relative
sliding. For contact along their edges, the depth-integrated normal and
tangential tractions $T_n$ and $\vect T_t$ (N\,m$^{-1}$) satisfy
$T_n\geq0$ and $\lVert\vect T_t\rVert\leq\mu_c T_n$, where $\mu_c$ is
the ice--ice edge-friction coefficient. Sliding resistance opposes relative
tangential motion, and the interacting bodies receive equal and opposite
contact forces.

When two floating ice sheets converge, their edges first transmit a
compressive load. Further convergence can lift one sheet over the other
(\emph{rafting}), or break and rearrange ice into rubble (\emph{ridging}).
These mechanisms accommodate horizontal shortening by redistributing ice
vertically. Supplementary Fig.~\ref{fig:vertical-redistribution} illustrates this physical
sequence. The plan-view model represents the associated horizontal resistance
and work, while the vertical deflection and rubble geometry remain unresolved.
The reduced description thus connects horizontal forces to the physical
cost of vertical deformation.

\paragraph{Initiation of rafting.}
Starting a physical overlap requires the interacting ice to bend away from its
floating equilibrium. Bending stiffness resists the curvature, while
hydrostatic buoyancy opposes the vertical displacement. For sheets with the
same elastic properties and thicknesses $h_i$ and $h_j$, the thinner sheet
provides the smaller flexural rigidity. We therefore define
\begin{equation}
 h_f=\min(h_i,h_j),\qquad
 D_f=\frac{E_fh_f^3}{12(1-\nu^2)},\qquad
 q_{\mathrm{init}}=C_b\sqrt{\rho_w gD_f}.
 \label{eq:initiation}
\end{equation}
The effective flexural modulus $E_f$ characterizes this local bending
response and is specified separately from the in-plane modulus $E$.
The rigidity $D_f$ has units N\,m. The quantity $q_{\mathrm{init}}$ is a
compressive force per active contact length (N\,m$^{-1}$): a uniformly loaded
length $L_s$ carries a total force $L_s q_{\mathrm{init}}$ at this threshold.

The square-root dependence follows from the competition between flexure
and buoyancy. Their characteristic length is
$\ell_f=(D_f/\rho_wg)^{1/4}$, giving a compressive load scale
$D_f/\ell_f^2=\sqrt{\rho_wgD_f}$.
The dimensionless coefficient $C_b$ accounts for the assumed edge and loading
geometry. At fixed material
properties, Eq.~\eqref{eq:initiation} gives
$q_{\mathrm{init}}\propto h_f^{3/2}$, so thicker ice needs a larger load to
initiate this flexural route. Floating-sheet models provide the mechanical
basis for such an initiation resistance \citep{Parmerter1975}.

\paragraph{Raft growth and sliding resistance.}
Once one sheet slides over or under the other, buoyancy presses the
submerged sheet against the overlying ice. The friction force increases
with the current overlap area $A_r$:
\begin{align}
 F_{\mathrm{raft,fric}}&=\mu_r(\rho_w-\rho_i)g\bar h A_r,
 \label{eq:raft}\\
 q_{\mathrm{raft}}&=q_0+
       \mu_r(\rho_w-\rho_i)g\bar h\,a,\qquad
 a=\frac{A_r}{L_s},\qquad q_0=q_{\mathrm{init}}.
 \label{eq:raftresistance}
\end{align}
Here $\bar h=(h_i+h_j)/2$ is a symmetric effective thickness and
$\mu_r$ is the friction coefficient on the horizontal overlap interface.
This friction is distinct from friction along an approximately vertical
floe edge. Equation~\eqref{eq:raftresistance} describes advancing rafting:
the front term $q_0$ expends work as new overlap is created, while the second
term resists sliding over the existing overlap. If the overlap decreases,
front creation ceases but sliding friction still opposes motion while the
sheets remain in contact. The area dependence is consistent with the
simple-rafting experiments of \citet{Tuhkuri2002}; the use of $\bar h$ for
unequal sheets is a model assumption.

\Needspace{9\baselineskip}
\paragraph{Rubble production and ridge growth.}
Ridging requires failure that allows the ice to break and rearrange.
Within the reduced description, the choice between continued rafting and
ridging depends on both this mechanical admissibility and the incremental
work required by each process. Once ridging is admissible,
the model compares the advancing raft resistance with
\begin{align}
 q_{\mathrm{ridge}}&=\sigma_r h_{\mathrm{feed}},\qquad
 \dd W_{\mathrm{ridge}}=q_{\mathrm{ridge}}\dd A_{\mathrm{ridge}},
 \label{eq:ridge}\\
 \dd V_{\mathrm{ice,ridge}}&=h_{\mathrm{feed}}\dd A_{\mathrm{ridge}},\qquad
 V_{\mathrm{bulk,ridge}}=\frac{V_{\mathrm{ice,ridge}}}{1-n_r}.
 \label{eq:ridgevolume}
\end{align}
Here $\sigma_r$ is a nominal process stress, $A_{\mathrm{ridge}}$ is the
irreversibly consumed planform area, $h_{\mathrm{feed}}$ is the thickness
of the ice supplied to the ridge, and $n_r$ is rubble porosity. For equal
participation of both sheets, $h_{\mathrm{feed}}=(h_i+h_j)/2$.
The ridge work represents unresolved fracture, rearrangement, sliding and
changes in gravitational potential energy.
Ridge volume classifies existing material and adds no second mass source.
Laboratory evidence shows that ice heterogeneity also affects the transition
from rafting to ridging \citep{Tuhkuri2002}.

Supplementary Fig.~\ref{fig:vertical-redistribution} summarizes the interaction
model's compressive contact, rafting and ridging mechanisms. Their activation
depends on the ice properties and loading: convergence can be accommodated
by ridging without an intervening rafting stage. Where floe contact produces
vertical redistribution in the simulations presented here, it proceeds by
ridging.

\subsection{Ice--land interactions}
\label{sec:coastal}
The primary ice--land representation is a fixed, one-dimensional shoreline
that supplies contact forces and supports explicitly assigned ice
attachments. Basal support in wet shallows is an independently optional
physical process. Both contribute external reactions to the ice momentum
budget, while the reference coastline and water level remain fixed.

\subsubsection{One-dimensional shoreline contact and breakable attachments}
\label{sec:shoreline}
The boundary of dry land is represented by an oriented curve $\Gamma_s$,
discretized into line segments with seaward normals $\vect n_s$ and local
tangents $\vect t_s$. The segments describe the coastline and island
boundaries; they carry no ice mass or material volume. The physical
distinction between bonded attachment and unbonded contact is illustrated
in Extended Data Fig.~\ref{fig:shoreline-contact}. The shoreline condition is
unilateral exclusion of dry land. With $g_s$ the
normal gap, positive toward water, the ideal contact conditions are
\begin{equation}
 g_s\geq0,\qquad Q_n\geq0,\qquad g_sQ_n=0,\qquad
 \vect Q_s=Q_n\vect n_s+Q_t\vect t_s,
 \label{eq:shoreline-contact}
\end{equation}
where $Q_n$ and $Q_t$ are force resultants per unit coastline length
(N\,m$^{-1}$). Unbonded ice can separate from the shore, whereas contact
provides a compressive reaction toward water. Tangential contact follows
the Coulomb bound
\begin{equation}
 |Q_t|\leq\mu_s Q_n,
 \label{eq:shoreline-friction}
\end{equation}
with $\mu_s$ the shoreline friction coefficient. Sticking supports a
tangential load within this bound; frictional sliding occurs at the bound
and dissipates work. Its direction opposes the irreversible tangential
slip. Shoreline friction depends on compression against the coast, whereas
the basal friction described in \nameref{sec:coastal-grounding} depends
on the upward load carried by the seabed beneath grounded ice.

Initially attached ice is specified on selected portions of $\Gamma_s$.
The initial ice edge and assigned coast share the same trace, although
their subdivisions may differ. An intact attachment fixes that ice trace
to the stationary coast and can transmit tension and shear. With
tension-positive normal stress $\sigma_n$ and shear stress $\tau$ at the
attachment, failure initiates when
\begin{equation}
 \sigma_n\geq\sigma_{t,c}\quad\text{or}\quad
 |\tau|\geq c_c+\tan\phi_c\,\max(-\sigma_n,0).
 \label{eq:coast-failure}
\end{equation}
The coastal tensile strength $\sigma_{t,c}$, cohesion $c_c$, friction angle
$\phi_c$ and fracture energies $G_{I,c}$ and $G_{II,c}$ are specified
independently of the corresponding interior-ice properties. Subsequent
cohesive softening reduces the tensile and cohesive shear resistance
irreversibly until detachment. Bonded area is the assigned ice-edge length
times its ice thickness, so subdividing the coast does not increase bond
strength or fracture work.

Shoreline contact remains available throughout attachment failure and
after detachment. A compressed attachment retains a residual pressure
when released: this pressure decreases on opening and is bounded by its
release value under further compression. Additional compressive
resistance comes from contact with the actual shoreline. Residual and
geometric compression contribute to frictional resistance at the original
interface without duplicating that resistance. Detached ice can contact
and slide along the coast again, but no new cohesive attachment is formed.

The geometry describes the water-facing boundary itself. The representation
does not resolve vertical beach ride-up or produce ridge volume from
shoreline penetration. Coastline position, attachment extent and material
parameters are documented with the experimental setup
(\nameref{sec:coastal-setup}).

\subsubsection{Bathymetric coastal support and basal friction}
\label{sec:coastal-grounding}
When enabled, grounding is determined from a separate static mesh of wet
shallows, including relevant offshore shoals.
Extended Data Fig.~\ref{fig:basal-support} illustrates the associated bed support and
opposing basal friction. Let $z_b(\vect x)$ be bed
elevation relative to the same datum as the fixed reference water level
$\eta_0$, and define positive water depth $D=\eta_0-z_b$. The local
floating draft and supported part of the ice domain $\Omega_i(t)$ are
\begin{equation}
 d_i=\frac{\rho_i}{\rho_w}h,\qquad
 \Omega_g(t)=\Omega_i(t)\cap
       \{\vect x:0<D(\vect x)<d_i(\vect x,t)\}.
 \label{eq:grounded-area}
\end{equation}
Within this wet supported area, a local vertical-equilibrium approximation
assigns the bed the ice weight remaining after hydrostatic buoyancy:
\begin{equation}
 p_b(\vect x,t)=g\,[\rho_i h(\vect x,t)-\rho_w D(\vect x)]_+,
 \qquad \vect x\in\Omega_g(t),
 \label{eq:basal-support}
\end{equation}
where $[a]_+=\max(a,0)$. The support vanishes as water depth reaches the
floating draft. It changes with ice thickness and position relative to
the bed.

The horizontal basal traction obeys the rate-independent Coulomb law
\begin{equation}
 \lVert\vect\tau_b\rVert\leq\mu_b p_b,\qquad
 \vect\tau_b=-\mu_b p_b\frac{\vect v}{\lVert\vect v\rVert}
 \quad\text{when }\lVert\vect v\rVert>0.
 \label{eq:coastal-friction}
\end{equation}
Here $\mu_b$ is the basal friction coefficient and $\vect v$ is
the ice velocity relative to the stationary bed. At rest, the traction can
balance horizontal loading up to the friction bound; during sliding, it
acts at that bound and opposes motion in any horizontal direction. For
uniform translational sliding over the supported area, the total basal
friction capacity is
\begin{equation}
 F_{b,\max}=\int_{\Omega_g}\mu_b p_b\dd A.
 \label{eq:basal-capacity}
\end{equation}
The frictional power per unit area satisfies
$\vect\tau_b\cdot\vect v\leq0$. The coefficient $\mu_b$ is independent of
the shoreline, ice--ice edge and rafting coefficients. When grounding is
disabled, $\vect\tau_b=\vect0$ and the shoreline contact and prescribed
attachments remain active.

\subsection{Shared material and numerical parameters}
\label{sec:design}\label{sec:parameters}\label{sec:coastal-setup}
The three channel experiments and the regional experiment share the material
and numerical inputs in Supplementary Tables~\ref{tab:parameters}
and~\ref{tab:experiments}. Ice cohesion is $c_0=10$ kPa, tensile strength
is $\sigma_t=10.8$ kPa and internal friction is $\tan\phi=0.45$.
Coastal attachments have $\sigma_{t,c}=12$ kPa, $c_c=12.5$ kPa and
$\tan\phi_c=0.30$; their tensile strength is distinct from that of the ice.
All four runs use finite-strain plane-stress elasticity,
$E_f=300$ MPa, an independently assigned flexural strength
$\sigma_f=200$ kPa and a 0.25-s timestep. The recorded material and shared
numerical controls agree across all four runs, apart from the prescribed
thickness: 1, 2 and 3 m in the channel and 1.6 m in Nares Strait.
Geometry, loading and duration remain specific to each experiment.

\subsection{Controlled channel geometry and loading}
\label{sec:simplified-setup}
The passage follows the type of process experiment used in sea-ice arching
studies \citep{West2022,Arlen2026}. In local coordinates, $y$ increases northward
and the channel extends from $y=0$ to 240 km, centred on $x=60$ km. Its banks
narrow from a width of 120 km at $y=0$ to 40 km at $y=80$ km, remain 40 km
apart to $y=120$ km, and widen to 120 km at $y=160$ km before continuing to
the northern end. The initial cover has area 20,800 km$^2$ and 13,662 triangles
with an equivalent linear element size $\sqrt{A_{e0}}$ of about 1 km.
Both banks supply shoreline contact through 268
segments, with 268 initial breakable attachments; the north and south ends
are open. Extended Data
Fig.~\ref{fig:channel-setup} shows the geometry and loading.

The cases have uniform thicknesses of 1, 2 and 3 m. The spatially uniform
southward wind is
\begin{equation}
 \vect U_a(t)=-U_{\max}\min(t/T_r,1)\vect e_y,\qquad
 U_{\max}=20\ \mathrm{m\,s^{-1}},\quad T_r=36\ \mathrm{h},
 \quad 0\leq t\leq72\ \mathrm{h}.
 \label{eq:channel-wind}
\end{equation}
There is no separate startup. Atmospheric stress is prescribed from the
wind velocity alone; the ocean is stationary but resists ice motion:
\begin{equation}
 \vect\tau_a^0=\rho_a C_a|\vect U_a|\vect U_a,\qquad
 \vect\tau_w^0=-\rho_w C_w|\vect v|\vect v.
 \label{eq:channel-drag}
\end{equation}
Both turning angles are zero and Coriolis forcing is disabled. A linear
wind-speed ramp therefore produces a quadratic stress increase.

\subsection{Satellite-derived regional geometry and coastline}
\label{sec:nares-setup}
The Nares Strait experiment begins from the ice extent on 28 June 2003,
the event studied by \citet{West2022}. The southern front and two northern
open leads are delineated from Terra MODIS corrected-reflectance imagery
and registered to the model coastline. In Terra MOD02QKM/MOD03 granule
A2003179.1915, southern-front scans span 19:15:27--19:15:33 UTC; the initial
environmental time is 19:15:30 UTC. The regional daily mosaic combines
overpasses, so that time does not apply simultaneously to all pixels.

The initial mesh has 19,020 triangles, 9,859 geometric vertices and area
28,813 km$^2$, with an equivalent linear element size of about 1 km in
EPSG:3413. Ice fills the registered
water polygon behind the front except for the delineated leads. The northern
computational cut is open. Resolved fjords are retained; mapped glacier
margins are treated as fixed boundaries with breakable attachments.
Glacier motion and bathymetric grounding are disabled.

Mapped OpenStreetMap land polygons supply the coastline. Features below
the ice resolution are removed or simplified; land is represented by line
segments rather than deformable two-dimensional elements. The regional
trajectory uses 1,362 shoreline segments and 611 initially attached ice edges
with zero initial span. The mapped coast extends beyond both open exits,
including 60 km of southern coverage. Artificial domain cuts have no coastal attachments.
Extended Data Fig.~\ref{fig:domain} uses this same shoreline.

\subsection{Historical forcing and the simulation clock}
Ten-metre winds come from CARRA-West analyses on the native 2.5-km grid
at three-hour intervals \citep{CARRASingleLevels}. Wind speed and direction
are converted to true eastward and northward components. Ocean forcing
combines daily GLORYS12V1 velocities at approximately 0.49-m depth
\citep{GLORYS12} with the barotropic Arc2kmTM prediction
\citep{HowardPadman2021}. The eight tidal constituents are M$_2$, S$_2$,
N$_2$, K$_2$, K$_1$, O$_1$, P$_1$ and Q$_1$; nodal corrections are applied
and inferred minor constituents are omitted. Tidal transports divided by
model water-column depth supply velocities added to the background current.

GLORYS daily means are assigned to the centre of their averaging day.
Combined currents are stored at 30-min intervals. Spatially sampled wind
and current components are linearly interpolated in time and refreshed
in the mechanical calculation every 20 s. Missing currents in unresolved
coastal waters are extended from donors along connected-water paths,
retaining donor vectors and tidal phase. This supplies forcing in retained
fjords without resolving their circulation. Geographic components are rotated
to an orthonormal local basis for the projected model. Relative-velocity
drag follows Eq.~\eqref{eq:drag}, with $\theta_a=0^\circ$ and
$\theta_w=23^\circ$ counterclockwise. Coriolis forcing is active and
sea-surface-tilt forcing is disabled.

The forcing plots (Extended Data Fig.~\ref{fig:nares-wind}) use fixed initial
ice-cell centroids. Their mean is weighted by initial cell area; shading
spans the full spatial minimum--maximum range.
This fixed footprint separates environmental variability from changes in
ice extent. During the calculation, forcing is evaluated at moving locations.

A one-hour mechanical startup increases wind and current velocities from
zero while holding the first weather record. The resulting state is retained,
followed by the complete six-day environmental record:
\begin{equation}
 t_{\mathrm{weather}}=\max(0,t_{\mathrm{elapsed}}-1\ \mathrm{h}),\qquad
 0\leq t_{\mathrm{elapsed}}\leq145\ \mathrm{h}.
 \label{eq:nares-clock}
\end{equation}
Environmental zero is 19:15:30 UTC on 28 June 2003 and the record ends at
the same UTC on 4 July.

\subsection{Independent assessment of the tidal-current construction}
Healy shipboard ADCP observations \citep{Muenchow2013ADCP,Muenchow2006}
provide 579 accepted profiles from repeated Kennedy Channel crossings on
4--6 August 2003 (Extended Data Fig.~\ref{fig:nares-current-validation}).
Observed and GLORYS velocities are averaged over the same accepted measured
depths between 50 and 200 m. The depth-uniform tide is evaluated at each
profile's UTC and position. Accepted bins require at least 75\% good water
and bottom-track pings, absolute error and vertical velocities no greater
than 0.10~m\,s$^{-1}$, reported velocity standard deviation no greater than
0.15~m\,s$^{-1}$ and a three-beam fraction no greater than 25\%.
The deepest 15\% of the water column is excluded. Navigation and bottom-track
ship-reference velocities must agree within 0.10~m\,s$^{-1}$.
Each profile requires at least six accepted bins spanning at least 100 m
within the 50--200-m interval, with finite observations and background
predictions at the same depths. The Kennedy subset lies between
80.4 and 80.65$^\circ$N on 4--6 August. No phase, amplitude or direction
is adjusted to improve agreement.

For paired horizontal vectors $\vect u_k^m,\vect u_k^o$, the vector error is
\begin{equation}
 \mathrm{RMSE}_v=\left[\frac{1}{n}\sum_{k=1}^n
       \lVert\vect u_k^m-\vect u_k^o\rVert^2\right]^{1/2}.
 \label{eq:current-rmse}
\end{equation}
The centred vector correlation is the sum of dot products of demeaned
vectors divided by the square root of the product of their summed squared
magnitudes.

\subsection{Satellite selection, registration and display}
One daily MODIS composite is chosen by assessing cloud obscuration and
ice/coast visibility in both regional and arch views: Terra on 28 and
30 June and 1 July; Aqua on 29 June and 2--4 July. Clouds obscure much of
the southern arch on 30 June.

The initial image is compared with the prescribed pre-startup cover.
Subsequent states are the stored outputs nearest nominal 19:15:30 UTC;
the largest sampling offset is 1 min 55.25 s. The three-day state is 29 s
later than nominal; the six-day endpoint is saved at the exact target time.
The daily pairing is nominal because later composites combine multiple
acquisition times.

All maps use actual deformed positions and a common 110-km square arch view.
The regional panels share a fixed crop spanning eastings $-670$ to $-320$ km
and northings $-1185$ to $-850$ km in EPSG:3413.
White denotes simulated ice and blue water, including the adjoining southern
ocean beyond the mapped coastal coverage. The selected satellite image
supplies land and the remaining surrounding context. Across the simulation
figures, black lines mark original boundaries and fully broken fractures,
whether open or closed. Partially softened interfaces are omitted.

\section*{Data availability}
The study uses MODIS imagery and geolocation, CARRA-West atmospheric
reanalysis, GLORYS12V1 ocean reanalysis, Arc2kmTM tidal predictions,
OpenStreetMap coastlines and the 2003 Healy ADCP observations. Provider
references are given in Methods.

\section*{Code availability}
\tanuki{} is proprietary commercial software. The manuscript describes the
governing physics, experimental inputs and output definitions.

\section*{Use of AI assistance}
Generative AI tools assisted with research and manuscript preparation.
Responsibility for the analysis and manuscript rests with the authors.

\clearpage
\begingroup\small
\setlength{\bibsep}{1pt}
\bibliographystyle{unsrtnat}
\bibliography{references}

\begin{thebibliography}{39}
\providecommand{\natexlab}[1]{#1}
\providecommand{\url}[1]{\texttt{#1}}
\expandafter\ifx\csname urlstyle\endcsname\relax
  \providecommand{\doi}[1]{doi: #1}\else
  \providecommand{\doi}{doi: \begingroup \urlstyle{rm}\Url}\fi

\bibitem[Hibler(1979)]{Hibler1979}
W.~D. Hibler, III.
\newblock A dynamic thermodynamic sea ice model.
\newblock \emph{Journal of Physical Oceanography}, 9\penalty0 (4):\penalty0
  815--846, 1979.
\newblock \doi{10.1175/1520-0485(1979)009<0815:ADTSIM>2.0.CO;2}.

\bibitem[Feltham(2008)]{Feltham2008}
Daniel~L. Feltham.
\newblock Sea ice rheology.
\newblock \emph{Annual Review of Fluid Mechanics}, 40:\penalty0 91--112, 2008.
\newblock \doi{10.1146/annurev.fluid.40.111406.102151}.

\bibitem[Lepp{\"a}ranta(2011)]{Lepparanta2011}
Matti Lepp{\"a}ranta.
\newblock \emph{The Drift of Sea Ice}.
\newblock Springer, Berlin, Heidelberg, 2nd edition, 2011.
\newblock \doi{10.1007/978-3-642-04683-4}.

\bibitem[{\'{O}}lason et~al.(2022){\'{O}}lason, Boutin, Korosov, Rampal,
  Williams, Kimmritz, Dansereau, and Samak{\'e}]{Olason2022}
Einar {\'{O}}lason, Guillaume Boutin, Anton Korosov, Pierre Rampal, Timothy
  Williams, Madlen Kimmritz, V{\'e}ronique Dansereau, and Abdoulaye Samak{\'e}.
\newblock A new brittle rheology and numerical framework for large-scale
  sea-ice models.
\newblock \emph{Journal of Advances in Modeling Earth Systems}, 14\penalty0
  (8):\penalty0 e2021MS002685, 2022.
\newblock \doi{10.1029/2021MS002685}.
\newblock URL \url{https://doi.org/10.1029/2021MS002685}.

\bibitem[Weiss(2013)]{Weiss2013}
J{\'e}r{\^o}me Weiss.
\newblock \emph{Drift, Deformation, and Fracture of Sea Ice: A Perspective
  Across Scales}.
\newblock Springer, Dordrecht, 2013.
\newblock \doi{10.1007/978-94-007-6202-2}.

\bibitem[{\'{O}}lason(2012)]{Olason2012}
Einar~{\"O}rn {\'{O}}lason.
\newblock \emph{Dynamical modelling of {Kara Sea} land-fast ice}.
\newblock PhD thesis, Universit{\"a}t Hamburg, 2012.
\newblock URL \url{https://ediss.sub.uni-hamburg.de/handle/ediss/4429}.

\bibitem[Kirillov et~al.(2021)Kirillov, Babb, Komarov, Dmitrenko, Ehn, Worden,
  Candlish, Rysgaard, and Barber]{Kirillov2021}
S.~Kirillov, D.~G. Babb, A.~S. Komarov, I.~Dmitrenko, J.~K. Ehn, E.~Worden,
  L.~Candlish, S.~Rysgaard, and D.~G. Barber.
\newblock On the physical settings of ice bridge formation in {Nares Strait}.
\newblock \emph{Journal of Geophysical Research: Oceans}, 126\penalty0
  (8):\penalty0 e2021JC017331, 2021.
\newblock \doi{10.1029/2021JC017331}.
\newblock URL \url{https://doi.org/10.1029/2021JC017331}.

\bibitem[Moore et~al.(2021)Moore, Howell, Brady, Xu, and McNeil]{Moore2021}
G.~W.~K. Moore, S.~E.~L. Howell, M.~Brady, X.~Xu, and K.~McNeil.
\newblock Anomalous collapses of {Nares Strait} ice arches leads to enhanced
  export of {Arctic} sea ice.
\newblock \emph{Nature Communications}, 12:\penalty0 1, 2021.
\newblock \doi{10.1038/s41467-020-20314-w}.
\newblock URL \url{https://doi.org/10.1038/s41467-020-20314-w}.

\bibitem[Dumont et~al.(2009)Dumont, Gratton, and Arbetter]{Dumont2009}
Dany Dumont, Yves Gratton, and Todd~E. Arbetter.
\newblock Modeling the dynamics of the {North Water Polynya} ice bridge.
\newblock \emph{Journal of Physical Oceanography}, 39\penalty0 (6):\penalty0
  1448--1461, 2009.
\newblock \doi{10.1175/2008JPO3965.1}.
\newblock URL \url{https://doi.org/10.1175/2008JPO3965.1}.

\bibitem[Rasmussen et~al.(2010)Rasmussen, Kliem, and Kaas]{Rasmussen2010}
Till A.~S. Rasmussen, Nicolai Kliem, and Eigil Kaas.
\newblock Modelling the sea ice in the {Nares Strait}.
\newblock \emph{Ocean Modelling}, 35\penalty0 (3):\penalty0 161--172, 2010.
\newblock \doi{10.1016/j.ocemod.2010.07.003}.
\newblock URL \url{https://doi.org/10.1016/j.ocemod.2010.07.003}.

\bibitem[Rallabandi et~al.(2017{\natexlab{a}})Rallabandi, Zheng, Winton, and
  Stone]{Rallabandi2017a}
Bhargav Rallabandi, Zhong Zheng, Michael Winton, and Howard~A. Stone.
\newblock Formation of sea ice bridges in narrow straits in response to wind
  and water stresses.
\newblock \emph{Journal of Geophysical Research: Oceans}, 122\penalty0
  (7):\penalty0 5588--5610, 2017{\natexlab{a}}.
\newblock \doi{10.1002/2017JC012822}.
\newblock URL \url{https://doi.org/10.1002/2017JC012822}.

\bibitem[Rallabandi et~al.(2017{\natexlab{b}})Rallabandi, Zheng, Winton, and
  Stone]{Rallabandi2017b}
Bhargav Rallabandi, Zhong Zheng, Michael Winton, and Howard~A. Stone.
\newblock Wind-driven formation of ice bridges in straits.
\newblock \emph{Physical Review Letters}, 118\penalty0 (12):\penalty0 128701,
  2017{\natexlab{b}}.
\newblock \doi{10.1103/PhysRevLett.118.128701}.
\newblock URL \url{https://doi.org/10.1103/PhysRevLett.118.128701}.

\bibitem[Dansereau et~al.(2017)Dansereau, Weiss, Saramito, Lattes, and
  Coche]{Dansereau2017}
V{\'e}ronique Dansereau, J{\'e}r{\^o}me Weiss, Pierre Saramito, Philippe
  Lattes, and Edmond Coche.
\newblock Ice bridges and ridges in the {Maxwell-EB} sea ice rheology.
\newblock \emph{The Cryosphere}, 11\penalty0 (5):\penalty0 2033--2058, 2017.
\newblock \doi{10.5194/tc-11-2033-2017}.
\newblock URL \url{https://doi.org/10.5194/tc-11-2033-2017}.

\bibitem[Plante et~al.(2020)Plante, Tremblay, Losch, and Lemieux]{Plante2020}
Mathieu Plante, Bruno Tremblay, Martin Losch, and Jean-Fran{\c{c}}ois Lemieux.
\newblock Landfast sea ice material properties derived from ice bridge
  simulations using the {Maxwell} elasto-brittle rheology.
\newblock \emph{The Cryosphere}, 14\penalty0 (6):\penalty0 2137--2157, 2020.
\newblock \doi{10.5194/tc-14-2137-2020}.
\newblock URL \url{https://tc.copernicus.org/articles/14/2137/2020/}.

\bibitem[Plante and Tremblay(2021)]{Plante2021}
Mathieu Plante and L.~Bruno Tremblay.
\newblock A generalized stress correction scheme for the {Maxwell}
  elasto-brittle rheology: impact on the fracture angles and deformations.
\newblock \emph{The Cryosphere}, 15:\penalty0 5623--5638, 2021.
\newblock \doi{10.5194/tc-15-5623-2021}.
\newblock URL \url{https://doi.org/10.5194/tc-15-5623-2021}.

\bibitem[Bourgett et~al.(2025)Bourgett, Losch, and Plante]{Bourgett2025}
Mirjam Bourgett, Martin Losch, and Mathieu Plante.
\newblock Comparing heterogeneity of sea-ice models with viscous-plastic and
  {Maxwell} elasto-brittle rheology.
\newblock \emph{Annals of Glaciology}, 66:\penalty0 e4, 2025.
\newblock \doi{10.1017/aog.2024.40}.
\newblock URL \url{https://doi.org/10.1017/aog.2024.40}.

\bibitem[Herman(2016)]{Herman2016}
Agnieszka Herman.
\newblock Discrete-element bonded-particle sea ice model {DESIgn}, version 1.3a
  -- model description and implementation.
\newblock \emph{Geoscientific Model Development}, 9\penalty0 (3):\penalty0
  1219--1241, 2016.
\newblock \doi{10.5194/gmd-9-1219-2016}.
\newblock URL \url{https://doi.org/10.5194/gmd-9-1219-2016}.

\bibitem[West et~al.(2022)West, O'Connor, Parno, Krackow, and
  Polashenski]{West2022}
Brendan West, Devin O'Connor, Matthew Parno, Max Krackow, and Christopher
  Polashenski.
\newblock Bonded discrete element simulations of sea ice with non-local
  failure: Applications to {Nares Strait}.
\newblock \emph{Journal of Advances in Modeling Earth Systems}, 14\penalty0
  (6):\penalty0 e2021MS002614, 2022.
\newblock \doi{10.1029/2021MS002614}.
\newblock URL \url{https://doi.org/10.1029/2021MS002614}.

\bibitem[{\AA}str{\"o}m et~al.(2024){\AA}str{\"o}m, Robertsen, Haapala,
  Poloj{\"a}rvi, Uiboupin, and Maljutenko]{Astrom2024}
Jan {\AA}str{\"o}m, Fredrik Robertsen, Jari Haapala, Arttu Poloj{\"a}rvi, Rivo
  Uiboupin, and Ilja Maljutenko.
\newblock A large-scale high-resolution numerical model for sea-ice
  fragmentation dynamics.
\newblock \emph{The Cryosphere}, 18\penalty0 (5):\penalty0 2429--2442, 2024.
\newblock \doi{10.5194/tc-18-2429-2024}.
\newblock URL \url{https://tc.copernicus.org/articles/18/2429/2024/}.

\bibitem[{\AA}str{\"o}m and Poloj{\"a}rvi(2024)]{AstromPolojarvi2024}
Jan~A. {\AA}str{\"o}m and Arttu Poloj{\"a}rvi.
\newblock High-resolution fracture dynamics simulation of pack-ice and
  drift-ice formation during sea ice break up events using the {HiDEM2.0} code.
\newblock \emph{Geophysical Research Letters}, 51\penalty0 (18):\penalty0
  e2024GL110552, 2024.
\newblock \doi{10.1029/2024GL110552}.
\newblock URL \url{https://doi.org/10.1029/2024GL110552}.

\bibitem[Gribanov et~al.(2025)Gribanov, Waseda, Taylor, and
  Turnbull]{Gribanov2025}
Igor Gribanov, Takuji Waseda, Rocky Taylor, and Ian Turnbull.
\newblock Application of the material point method for simulating sea ice
  breakup.
\newblock In \emph{Proceedings of the 28th International Conference on Port and
  Ocean Engineering under Arctic Conditions ({POAC} 2025)}, St. John's,
  Newfoundland and Labrador, Canada, 2025.
\newblock URL \url{https://www.poac.com/Papers/2025/pdf/POAC25_paper_71.pdf}.
\newblock Paper 71; 13--17 July 2025.

\bibitem[Arlen et~al.(2026)Arlen, Wilson, Dansereau, Lai, and Meng]{Arlen2026}
Lexi Arlen, Earle Wilson, V{\'e}ronique Dansereau, Ching-Yao Lai, and Yue Meng.
\newblock A minimal bonded discrete element model for sea ice breakup.
\newblock EGUsphere preprint, 2026.
\newblock URL \url{https://doi.org/10.5194/egusphere-2026-3166}.
\newblock Discussion preprint, posted 1 September 2026; publication status
  checked 27 October 2026.

\bibitem[Damsgaard et~al.(2018)Damsgaard, Adcroft, and
  Sergienko]{Damsgaard2018}
A.~Damsgaard, A.~Adcroft, and O.~Sergienko.
\newblock Application of discrete element methods to approximate sea ice
  dynamics.
\newblock \emph{Journal of Advances in Modeling Earth Systems}, 10\penalty0
  (9):\penalty0 2228--2244, 2018.
\newblock \doi{10.1029/2018MS001299}.
\newblock URL \url{https://doi.org/10.1029/2018MS001299}.

\bibitem[Manucharyan and Montemuro(2022)]{Manucharyan2022}
Georgy~E. Manucharyan and Brandon~P. Montemuro.
\newblock {SubZero}: A sea ice model with an explicit representation of the
  floe life cycle.
\newblock \emph{Journal of Advances in Modeling Earth Systems}, 14\penalty0
  (12):\penalty0 e2022MS003247, 2022.
\newblock \doi{10.1029/2022MS003247}.
\newblock URL \url{https://doi.org/10.1029/2022MS003247}.

\bibitem[Montemuro and Manucharyan(2025)]{Montemuro2025}
Brandon~P. Montemuro and Georgy~E. Manucharyan.
\newblock The role of islands in sea ice transport through {Nares Strait}.
\newblock \emph{Journal of Geophysical Research: Oceans}, 130\penalty0
  (12):\penalty0 e2025JC022357, 2025.
\newblock \doi{10.1029/2025JC022357}.
\newblock URL \url{https://doi.org/10.1029/2025JC022357}.

\bibitem[Lilja et~al.(2021)Lilja, Poloj{\"a}rvi, Tuhkuri, and
  Paavilainen]{Lilja2021}
Ville-Pekka Lilja, Arttu Poloj{\"a}rvi, Jukka Tuhkuri, and Jani Paavilainen.
\newblock Finite-discrete element modelling of sea ice sheet fracture.
\newblock \emph{International Journal of Solids and Structures},
  217--218:\penalty0 228--258, 2021.
\newblock \doi{10.1016/j.ijsolstr.2020.11.028}.
\newblock URL \url{https://doi.org/10.1016/j.ijsolstr.2020.11.028}.

\bibitem[Lemieux et~al.(2024)Lemieux, Lipscomb, Craig, Bailey, Hunke, Blain,
  Rasmussen, Bentsen, Dupont, Hebert, and Allard]{Lemieux2024}
Jean-Fran{\c{c}}ois Lemieux, William~H. Lipscomb, Anthony Craig, David~A.
  Bailey, Elizabeth~C. Hunke, Philippe Blain, Till A.~S. Rasmussen, Mats
  Bentsen, Fr{\'e}d{\'e}ric Dupont, David Hebert, and Richard Allard.
\newblock {CICE} on a {C-grid}: new momentum, stress, and transport schemes for
  {CICEv6.5}.
\newblock \emph{Geoscientific Model Development}, 17:\penalty0 6703--6724,
  2024.
\newblock \doi{10.5194/gmd-17-6703-2024}.
\newblock URL \url{https://gmd.copernicus.org/articles/17/6703/2024/}.

\bibitem[{\'{O}}lason et~al.(2026){\'{O}}lason, Boutin, Williams, Korosov,
  Regan, Rheinl{\ae}nder, Rampal, Flocco, Samak{\'e}, Davy, Spain, and
  Chua]{Olason2026}
Einar {\'{O}}lason, Guillaume Boutin, Timothy Williams, Anton Korosov, Heather
  Regan, Jonathan Rheinl{\ae}nder, Pierre Rampal, Daniela Flocco, Abdoulaye
  Samak{\'e}, Richard Davy, Timothy Spain, and Sean Chua.
\newblock The next generation sea-ice model {neXtSIM}, version 2.
\newblock \emph{Geoscientific Model Development}, 19\penalty0 (14):\penalty0
  6467--6496, 2026.
\newblock \doi{10.5194/gmd-19-6467-2026}.
\newblock URL \url{https://gmd.copernicus.org/articles/19/6467/2026/}.

\bibitem[Vancoppenolle et~al.(2023)Vancoppenolle, Rousset, Blockley, Aksenov,
  Feltham, Fichefet, Garric, Gu{\'e}mas, Iovino, Keeley, Madec, Massonnet,
  Ridley, Schroeder, and Tietsche]{SI3Manual2023}
M.~Vancoppenolle, C.~Rousset, E.~Blockley, Y.~Aksenov, D.~Feltham, T.~Fichefet,
  G.~Garric, V.~Gu{\'e}mas, D.~Iovino, S.~Keeley, G.~Madec, F.~Massonnet,
  J.~Ridley, D.~Schroeder, and S.~Tietsche.
\newblock {SI3}, the {NEMO} sea ice engine.
\newblock Zenodo, 2023.
\newblock URL \url{https://zenodo.org/records/7534900}.
\newblock Software documentation, version 4.2release\_doc1.0.

\bibitem[Rampal et~al.(2016)Rampal, Bouillon, {\'{O}}lason, and
  Morlighem]{Rampal2016}
Pierre Rampal, Sylvain Bouillon, Einar {\'{O}}lason, and Mathieu Morlighem.
\newblock {neXtSIM}: a new {Lagrangian} sea ice model.
\newblock \emph{The Cryosphere}, 10:\penalty0 1055--1073, 2016.
\newblock \doi{10.5194/tc-10-1055-2016}.
\newblock URL \url{https://tc.copernicus.org/articles/10/1055/2016/}.

\bibitem[Kirillov et~al.(2022)Kirillov, Dmitrenko, Babb, Ehn, Koldunov,
  Rysgaard, Jensen, and Barber]{Kirillov2022}
Sergei Kirillov, Igor Dmitrenko, David~G. Babb, Jens~K. Ehn, Nikolay Koldunov,
  S{\o}ren Rysgaard, David Jensen, and David~G. Barber.
\newblock The role of oceanic heat flux in reducing thermodynamic ice growth in
  {Nares Strait} and promoting earlier collapse of the ice bridge.
\newblock \emph{Ocean Science}, 18\penalty0 (5):\penalty0 1535--1557, 2022.
\newblock \doi{10.5194/os-18-1535-2022}.
\newblock URL \url{https://os.copernicus.org/articles/18/1535/2022/}.

\bibitem[Ahmadi et~al.(2025)Ahmadi, McBride, Steinmann, and Saxena]{Ahmadi2025}
Masoud Ahmadi, Andrew McBride, Paul Steinmann, and Prashant Saxena.
\newblock Plane stress finite element modelling of arbitrary compressible
  hyperelastic materials.
\newblock \emph{Acta Mechanica}, 236:\penalty0 3975--3994, 2025.
\newblock \doi{10.1007/s00707-025-04310-z}.
\newblock URL \url{https://doi.org/10.1007/s00707-025-04310-z}.

\bibitem[Parmerter(1975)]{Parmerter1975}
R.~Reid Parmerter.
\newblock A model of simple rafting in sea ice.
\newblock \emph{Journal of Geophysical Research}, 80\penalty0 (15):\penalty0
  1948--1952, 1975.
\newblock \doi{10.1029/JC080i015p01948}.

\bibitem[Tuhkuri and Lensu(2002)]{Tuhkuri2002}
Jukka Tuhkuri and Mikko Lensu.
\newblock Laboratory tests on ridging and rafting of ice sheets.
\newblock \emph{Journal of Geophysical Research: Oceans}, 107\penalty0
  (C9):\penalty0 8--1--8--14, 2002.
\newblock \doi{10.1029/2001JC000848}.
\newblock URL \url{https://doi.org/10.1029/2001JC000848}.

\bibitem[{Copernicus Climate Change Service}(2021)]{CARRASingleLevels}
{Copernicus Climate Change Service}.
\newblock Arctic regional reanalysis on single levels from 1991 to present,
  2021.
\newblock URL
  \url{https://cds.climate.copernicus.eu/datasets/reanalysis-carra-single-levels}.
\newblock CARRA-West analyses; Copernicus Climate Data Store. Accessed October
  2026.

\bibitem[{Copernicus Marine Service}(n.d.)]{GLORYS12}
{Copernicus Marine Service}.
\newblock Global ocean physics reanalysis, n.d.
\newblock URL \url{https://doi.org/10.48670/moi-00021}.
\newblock GLORYS12V1 daily currents. Accessed October 2026.

\bibitem[Howard and Padman(2021)]{HowardPadman2021}
Susan~L. Howard and Laurie Padman.
\newblock {Arc2kmTM}: Arctic 2 kilometer tide model, 2021, 2021.
\newblock URL \url{https://doi.org/10.18739/A2D21RK6K}.
\newblock Arctic Data Center. Version 1 model files; archived source
  identifier.

\bibitem[Muenchow(2013)]{Muenchow2013ADCP}
Andreas Muenchow.
\newblock Canadian archipelago throughflow study: {ADCP} surveys 2003, 2013.
\newblock URL \url{https://doi.org/10.18739/A2ZS3X}.
\newblock Arctic Data Center.

\bibitem[M{\"u}nchow et~al.(2006)M{\"u}nchow, Melling, and
  Falkner]{Muenchow2006}
Andreas M{\"u}nchow, Humfrey Melling, and Kelly~K. Falkner.
\newblock An observational estimate of volume and freshwater flux leaving the
  arctic ocean through {Nares Strait}.
\newblock \emph{Journal of Physical Oceanography}, 36\penalty0 (11):\penalty0
  2025--2041, 2006.
\newblock \doi{10.1175/JPO2962.1}.
\newblock URL \url{https://doi.org/10.1175/JPO2962.1}.

\end{thebibliography}
\endgroup
\clearpage
\setcounter{figure}{0}
\renewcommand{\figurename}{Extended Data Fig.}
\renewcommand{\theHfigure}{ED.\arabic{figure}}

\begin{figure}[p]
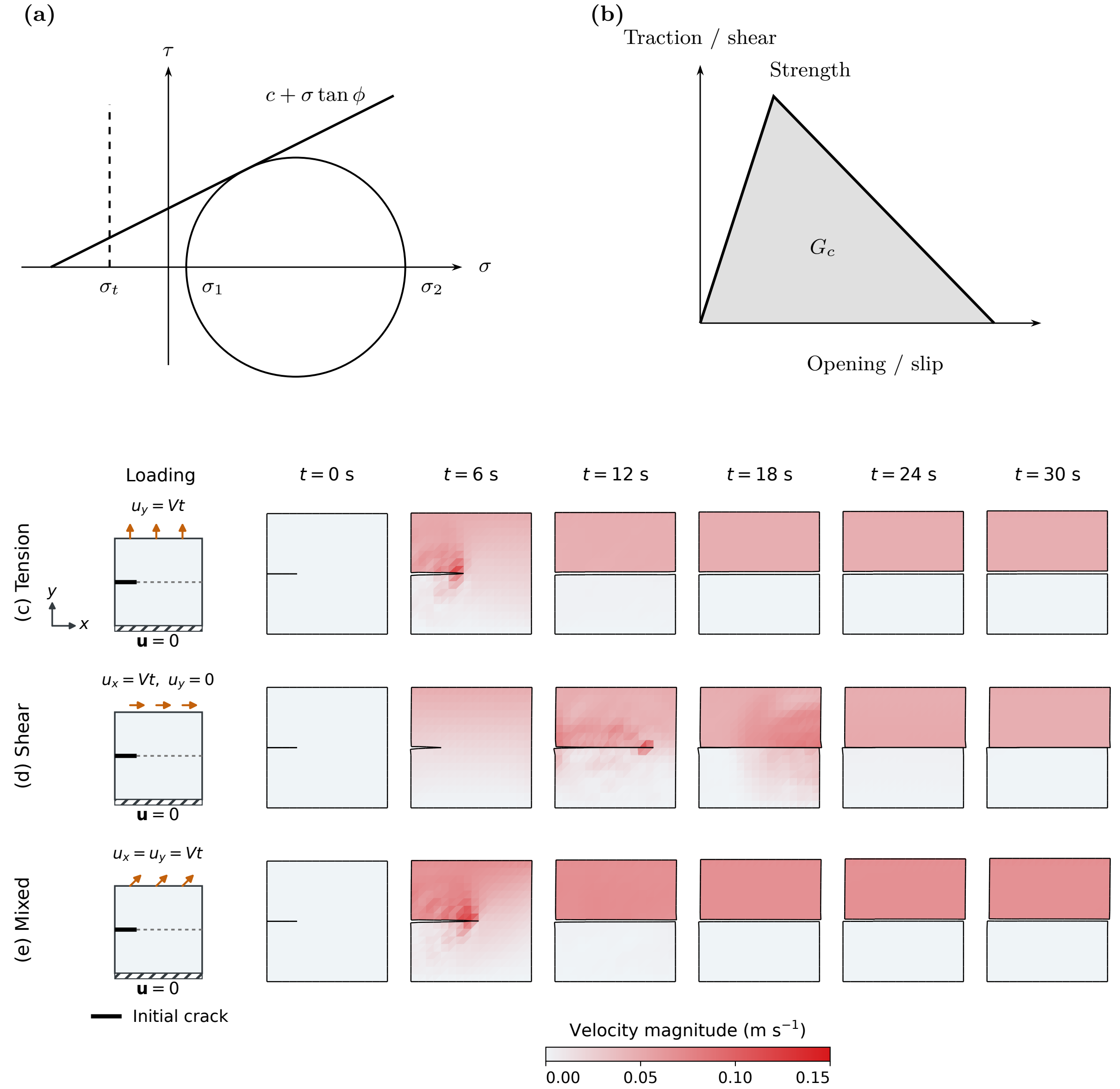

 \centering
 \includegraphics[width=\linewidth,height=.27\textheight,keepaspectratio,page=5]{figures.pdf}
 \par\medskip
 \includegraphics[width=\linewidth,height=.40\textheight,keepaspectratio,page=6]{figures.pdf}
 \caption{\textbf{Fracture laws and prescribed-path illustrations.}
 Upper panels: (a) schematic Mohr--Coulomb shear envelope and tensile cutoff,
 with compression-positive normal stress; (b) a generic bilinear cohesive
 envelope. The shaded full area is the monotonic cohesive work $G_c$;
 residual friction is excluded. Lower rows show (c) tension, (d) shear and
 (e) combined loading of a 2-km square specimen with a 500-m initial crack
 and a prescribed midline crack path. The first column gives boundary
 conditions; subsequent columns show speed at common times. Continuous
 displacement is enlarged 30-fold, and displacement jumps are separately
 rescaled to a maximum gap measure of 62.5 m in each panel. Gap widths
 are schematic. Black marks original boundaries and fully broken fractures,
 whether open or closed. Parameters for these prescribed-path
 kinematic examples are specified in Methods.}
 \label{fig:fracture-laws}\label{fig:fracture-modes}
\end{figure}
\clearpage

\begin{figure}[p]
 \centering
 \includegraphics[width=\linewidth,clip,page=7]{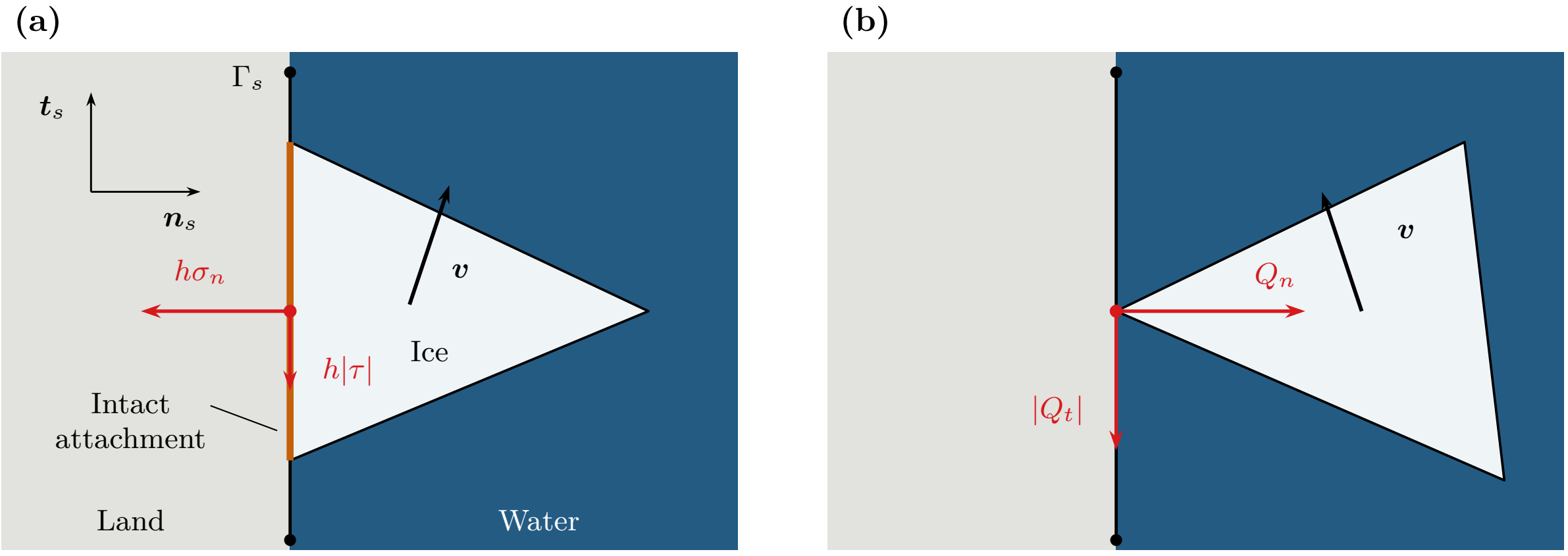}
 \caption{Ice interaction with a fixed one-dimensional coastal segment
 in plan view. (a) A triangular ice element is initially bonded along an
 edge coincident with the coast. Under tensile and shear loading, the
 intact attachment transmits the thickness-integrated tractions shown
 ($\sigma_n>0$, $\tau<0$ in this example). (b) An unbonded triangle
 touches the shoreline without overlap.
 Compression produces the seaward resultant $Q_n$; during upward
 tangential sliding ($v_t=\vect v\cdot\vect t_s>0$), friction
 $|Q_t|=\mu_s Q_n$ acts downward. Red arrows show reactions on the ice
 per unit coastline length (N\,m$^{-1}$); the land carries equal and
 opposite reactions. Black velocity arrows indicate ice motion, with an upward
 tangential component and a seaward (a) or landward (b) normal component.}
 \label{fig:shoreline-contact}
\end{figure}

\clearpage

\begin{figure}[p]
 \centering
 \includegraphics[clip,width=\linewidth,page=8]{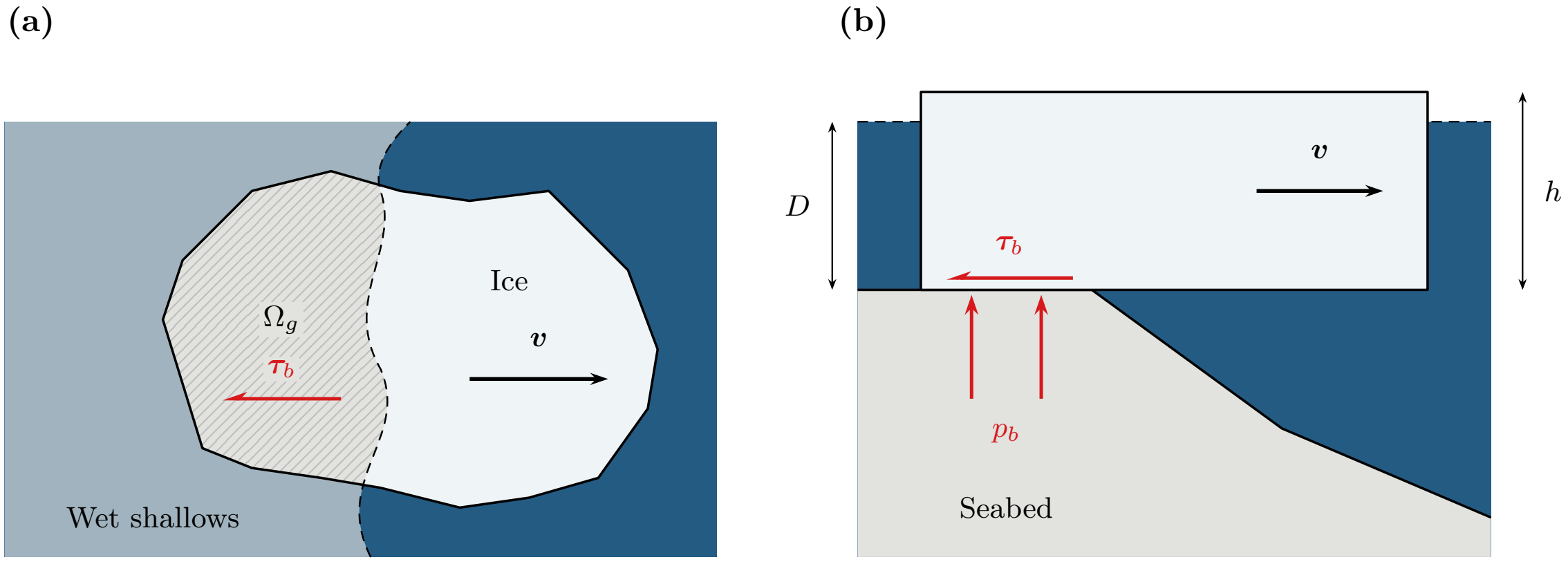}
 \caption{Bathymetric support and basal friction. (a) Plan view of an irregular
 floe overlapping a wet shelf. Hatching marks the supported area $\Omega_g$;
 the dashed curve separates the supporting shallows from deeper water.
 (b) Conceptual vertical section. In wet shallows with
 $0<D<d_i=(\rho_i/\rho_w)h$, the seabed
 supplies upward support pressure $p_b$. Basal traction $\vect\tau_b$ opposes the
 horizontal ice velocity $\vect v$, reaching $\mu_b p_b$ during sliding.
 The dashed line in (b) marks the fixed reference water level $\eta_0$.}
 \label{fig:basal-support}
\end{figure}

\clearpage

\begin{figure}[p]
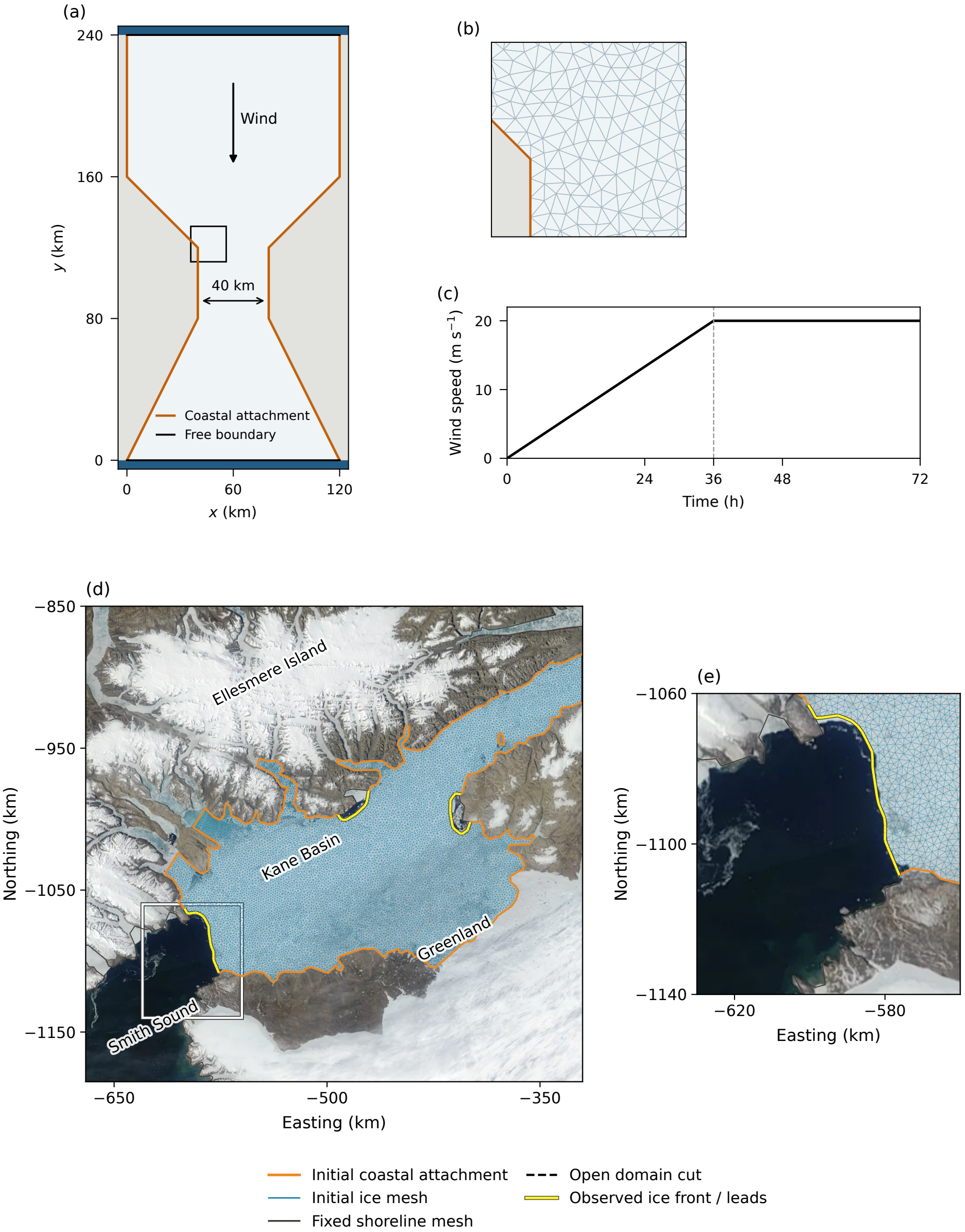

 \centering
 \includegraphics[width=\linewidth,height=.29\textheight,keepaspectratio,page=9]{figures.pdf}
 \par\medskip
 \includegraphics[width=\linewidth,height=.37\textheight,keepaspectratio,page=10]{figures.pdf}
 \caption{\textbf{Controlled and regional experimental settings.}
 Top: channel (a) ice extent, attached banks and free boundaries,
 (b) mesh detail and (c) prescribed wind history. The wind reaches
 20 m\,s$^{-1}$ at 36 h and remains constant to 72 h.
 Bottom: the 2003 Nares Strait (d) regional ice mesh and its
 1,362-segment shoreline and (e) southern-front detail over the 28 June
 Terra MODIS composite. Orange marks initial attachments, yellow the
 prescribed front and leads, and dashed black the open cut. The image
 prescribes the initial ice extent. Coordinates are EPSG:3413.
 Imagery: NASA EOSDIS GIBS.}
 \label{fig:channel-setup}\label{fig:domain}
\end{figure}
\clearpage

\begin{figure}[p]
 \centering
 \includegraphics[width=\linewidth,height=.67\textheight,keepaspectratio,page=11]{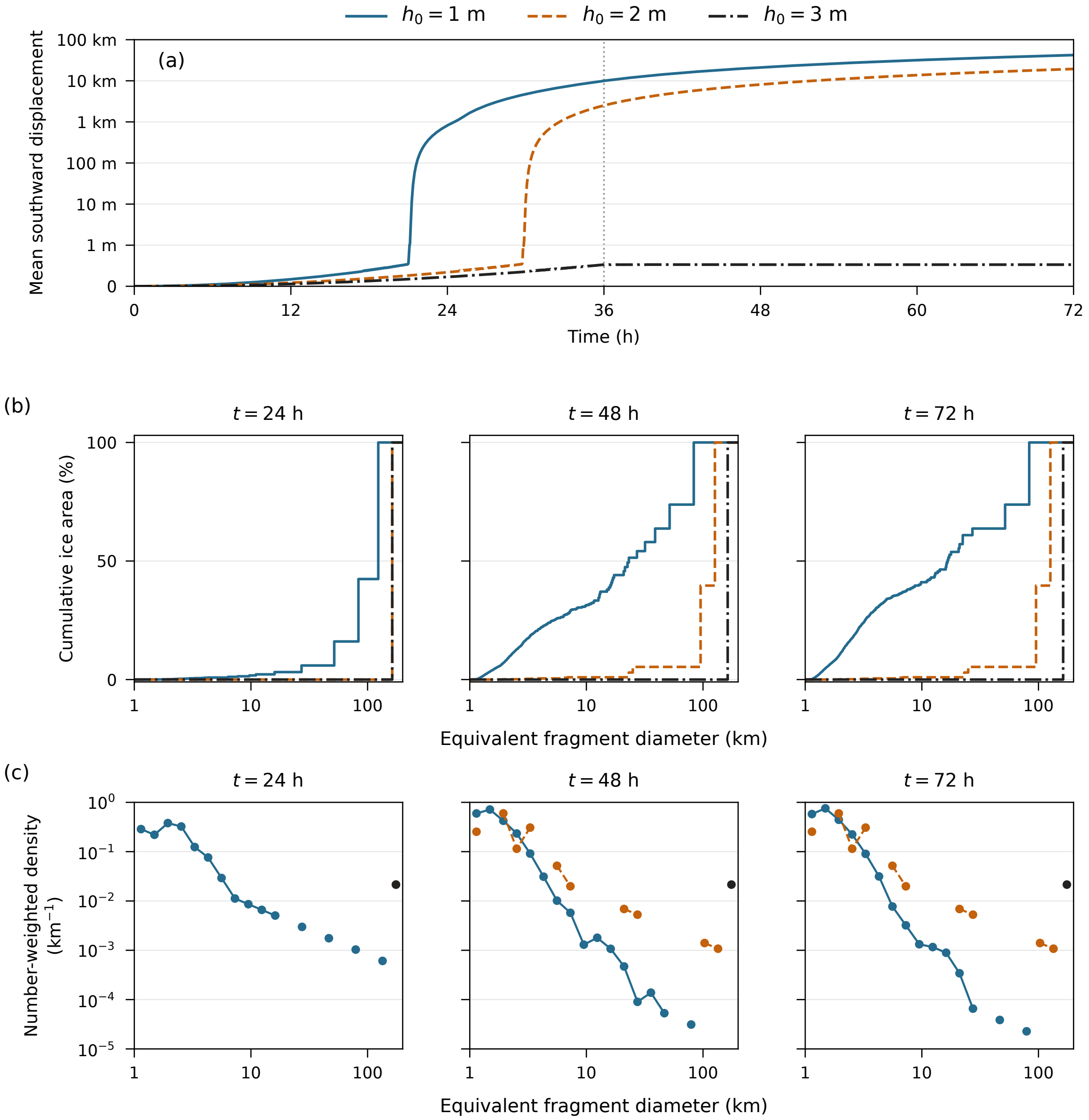}
 \caption{\textbf{Thickness-dependent transport and fragmentation.}
 Diagnostics for the channel experiments in Fig.~\ref{fig:channel-snapshots}.
 (a) Mass-weighted net southward
 displacement on a vertical axis that is linear from 0 to 1 m
 and logarithmic from 1 m to 100 km.
 The dotted line marks the end of the wind ramp at 36 h.
 (b) Cumulative fraction of reference ice area in fragments no larger than
 the indicated equivalent diameter, $d=\sqrt{4A/\pi}$ for fragment area $A$,
 at the three post-initial times in Fig.~\ref{fig:channel-snapshots}.
 (c) Number-weighted probability density at the same times, using 20 shared
 logarithmic diameter bins. Each ordinate is $N_j/(N\Delta d_j)$, where
 $N_j$ is the number of fragments in a bin of width $\Delta d_j$ and $N$
 is the total number of fragments. Points mark bin centres; empty bins
 are omitted on the logarithmic axis. Both distributions include
 coast-attached remnants and single-element fragments. The initial state
 contains one connected sheet in each case. Colours and line styles
 identify thickness throughout.}
 \label{fig:channel-histories}
\end{figure}

\clearpage

\begin{figure}[p]
 \centering
 \includegraphics[width=\linewidth,page=12]{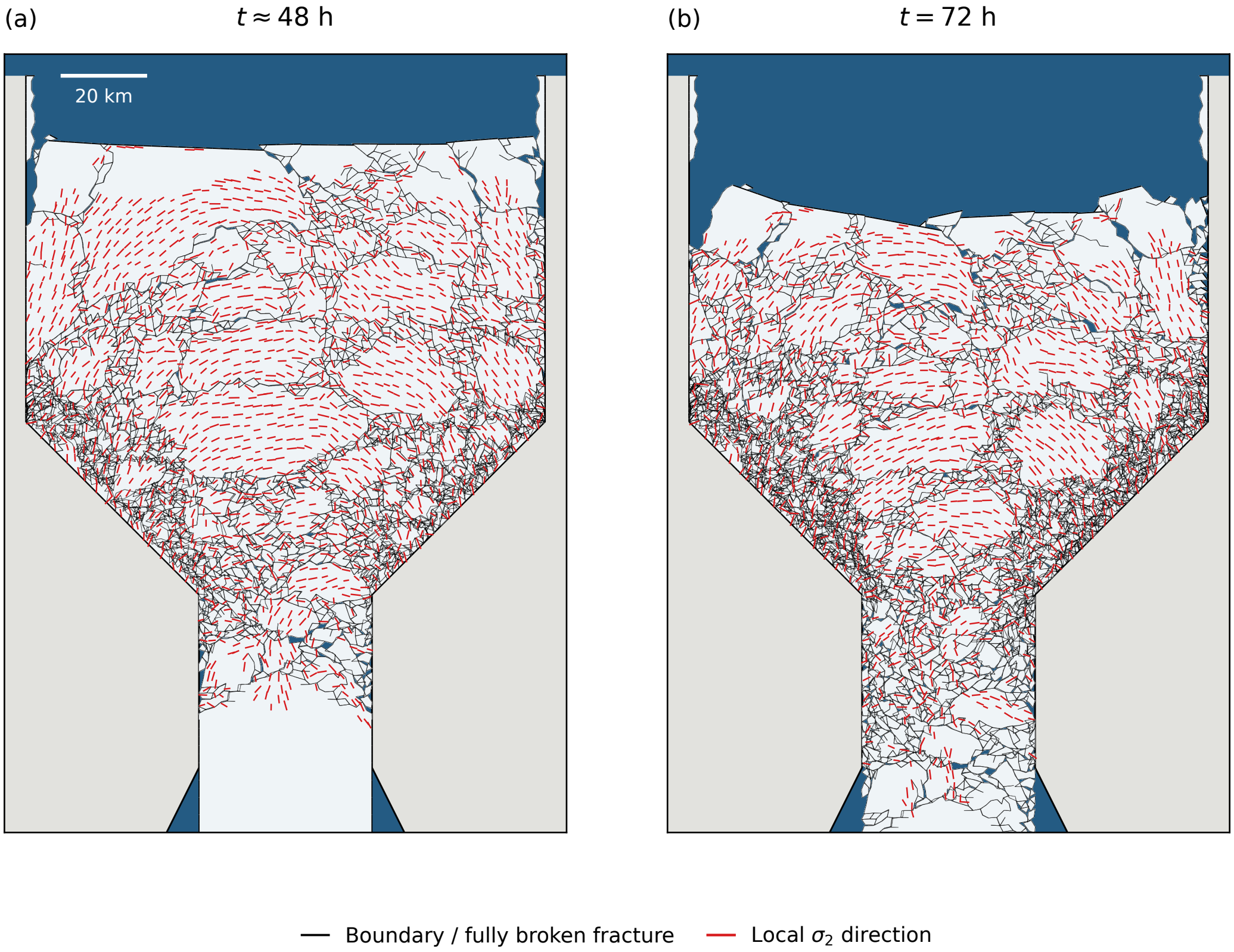}
 \caption{\textbf{Evolution of compressive-stress directions in fragmented ice.}
 Direction of the most
 compressive principal elastic stress, $\sigma_2$, for $h_0=1$ m at (a) 48.024 h
 and (b) 72 h. The fixed view covers the fragmented pack and
 constriction ($x=-5$--125 km, $y=65$--245 km).
 Ice has a uniform pale fill. Black lines mark original boundaries and fully
 broken fractures, whether open or closed.
 Red bars show the local $\sigma_2$ axis where
 $\sigma_2\geq10$ kPa and $\sigma_2-\sigma_1\geq5$ kPa, thinned for
 readability, using the compression-positive convention in
 Fig.~\ref{fig:channel-stress}. Bar length is set for visibility.
 Stresses in panel (a) are recovered
 approximately from stored single-precision displacements; panel (b)
 uses the full-precision stress in Fig.~\ref{fig:channel-stress}.}
 \label{fig:channel-stress-evolution}
\end{figure}

\clearpage

\begin{figure}[p]
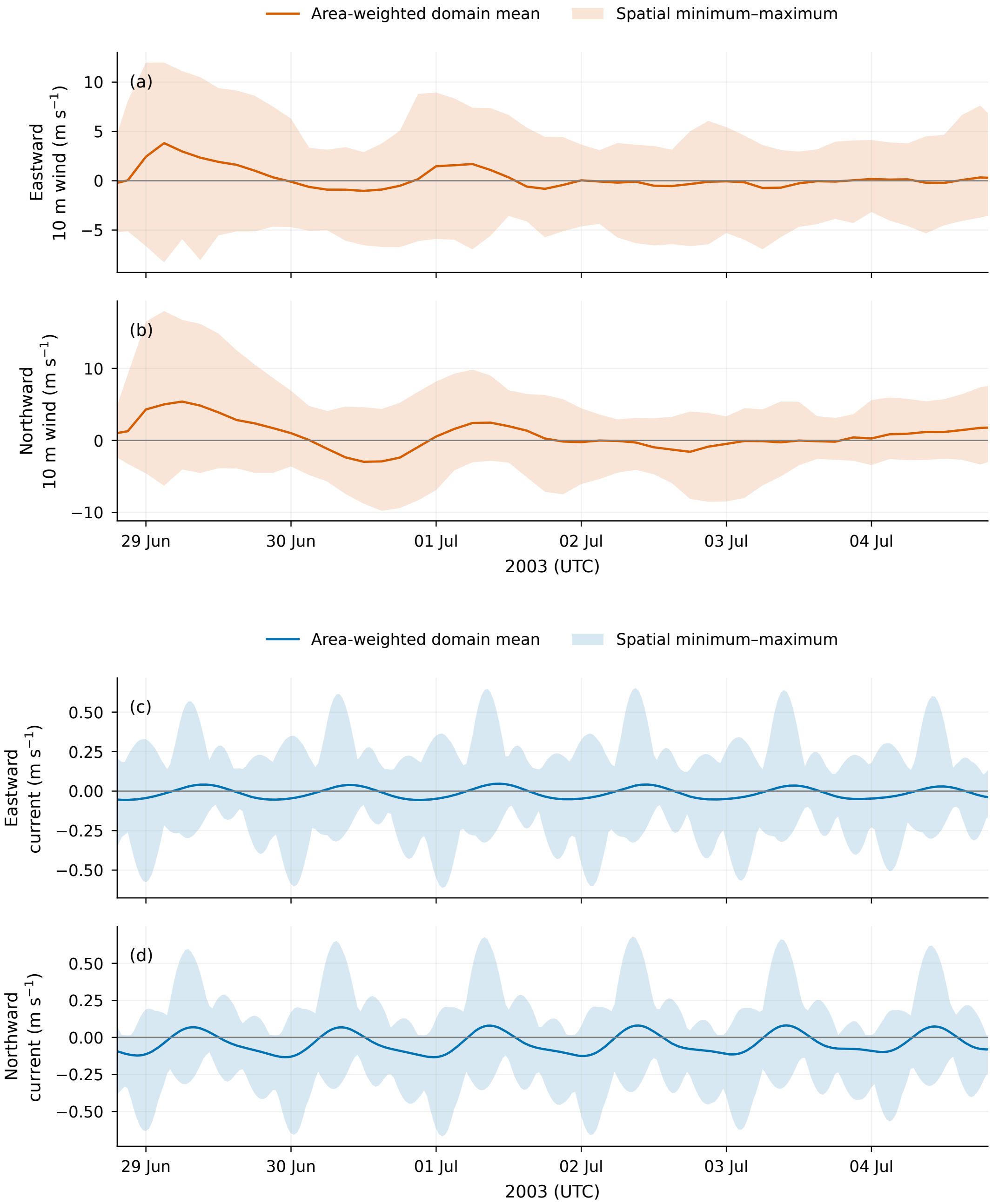

 \centering
 \includegraphics[width=\linewidth,height=.35\textheight,keepaspectratio,page=13]{figures.pdf}
 \par\medskip
 \includegraphics[width=\linewidth,height=.35\textheight,keepaspectratio,page=14]{figures.pdf}
 \caption{\textbf{Historical forcing over the six-day environmental record.}
 Panels (a,b): CARRA-West 10-m wind; (c,d): GLORYS12V1 near-surface
 current plus Arc2kmTM tides. Panels (a,c) show eastward and (b,d)
 northward components. Lines are initial-area-weighted means over
 fixed initial ice-cell centroids; shading is the full spatial range.
 Positive components point east and north. The
 separate one-hour mechanical startup is excluded.}
 \label{fig:nares-wind}\label{fig:nares-current}
\end{figure}
\clearpage

\begin{figure}[p]
 \centering
 \includegraphics[width=\linewidth,page=15]{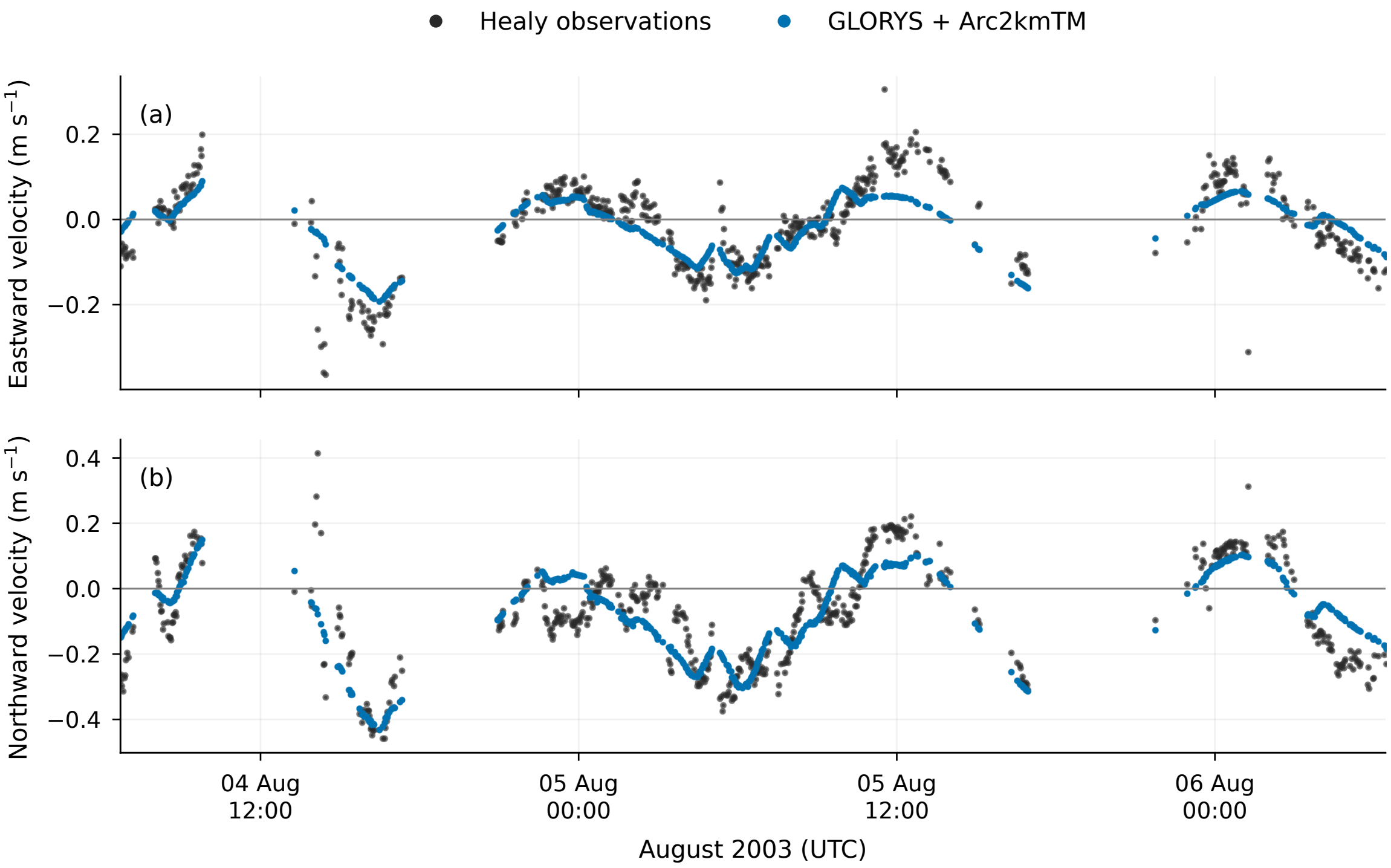}
 \caption{Independent comparison of (a) eastward and (b) northward current
 components during repeated Healy crossings in Kennedy Channel,
 4--6 August 2003. Grey points are quality-screened ADCP observations;
 blue points are GLORYS plus Arc2kmTM at matching positions, times and
 measured depths (50--200 m). Each point represents a moving-ship profile;
 gaps are retained. This is a separate current-model check, outside the
 simulated breakout period.}
 \label{fig:nares-current-validation}
\end{figure}

\clearpage

\begin{figure}[p]
 \centering
 \includegraphics[width=\linewidth,page=16]{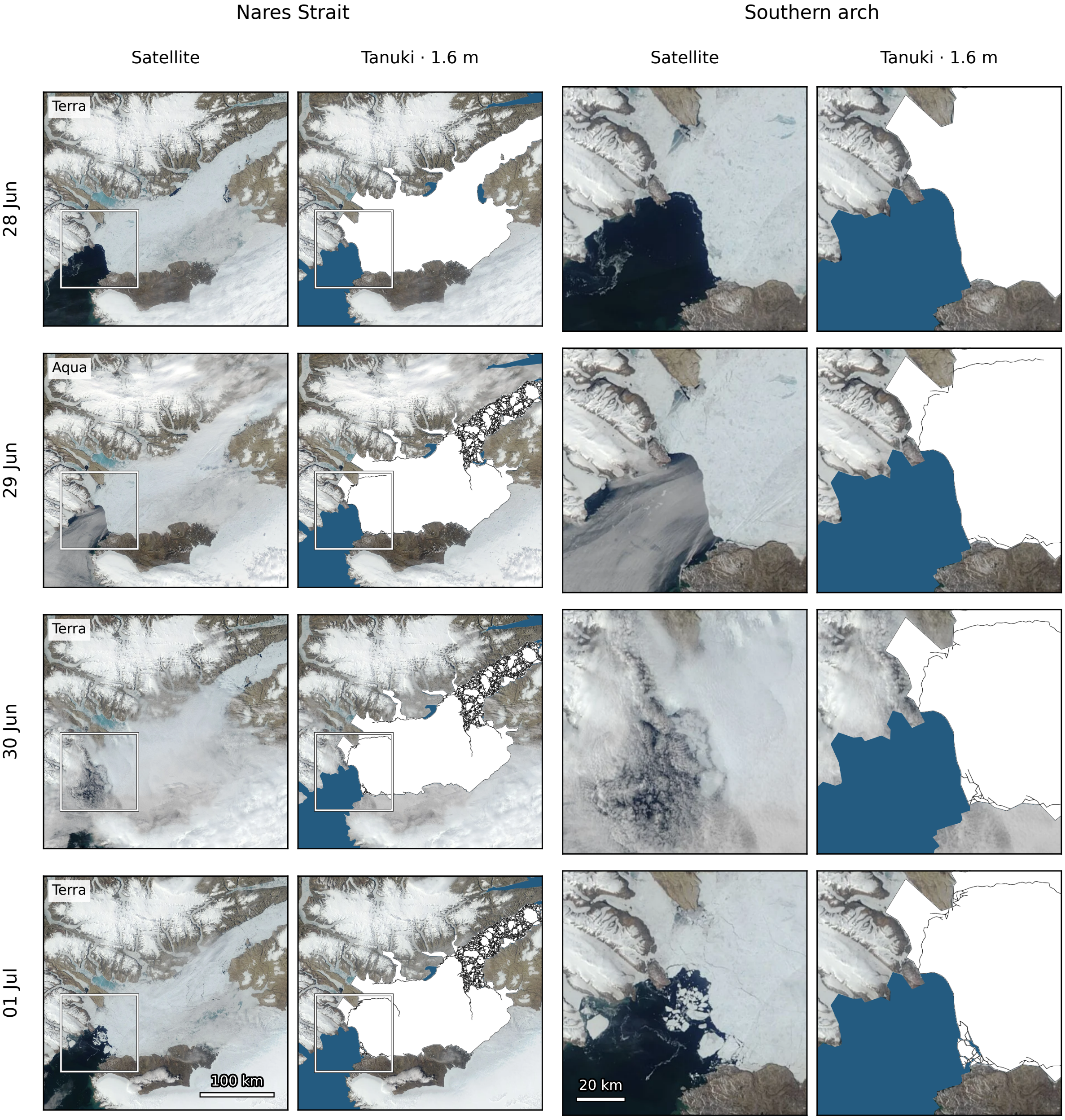}
 \caption{\textbf{Nares Strait breakup from 28 June to 1 July 2003.}
 Columns show the selected daily MODIS image and simulation over the
 regional crop for the 1.6-m cover, then the same pair enlarged within the outlined
 110-km square box. Satellite choice is labelled by row; clouds obscure much of the arch
 on 30 June. Simulation times are nominally 19:15 UTC; the first row is the
 pre-startup state. Daily composites combine multiple acquisition times.
 The same georeferenced image supplies land and outside-domain context in
 the model panels; blue denotes water. Ice is white at its actual
 deformed position; black marks original boundaries and fully broken
 fractures, whether open or closed. The 100- and 20-km
 bars apply to the regional and zoomed pairs, respectively.
 Imagery: NASA EOSDIS GIBS.}
 \label{fig:nares-comparison-early}
\end{figure}

\clearpage

\begin{figure}[p]
 \centering
 \includegraphics[width=\linewidth,page=17]{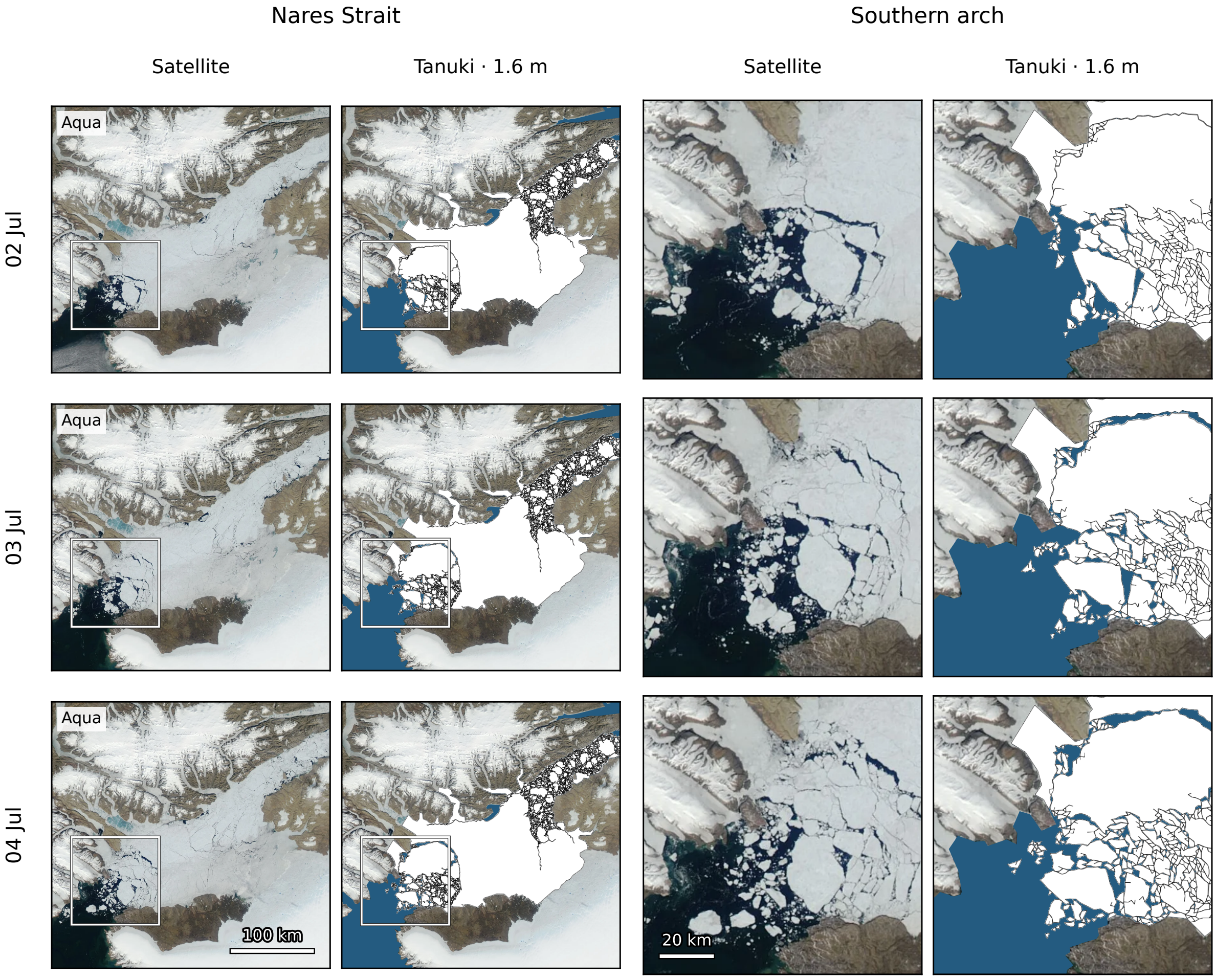}
 \caption{\textbf{Nares Strait breakup from 2 to 4 July 2003.}
 Continuation of Extended Data Fig.~\ref{fig:nares-comparison-early}, with the same
 four-column layout, 1.6-m case, extents, nominal daily pairing, edge
 convention and white ice. Aqua supplies the selected image and land
 background for each date. Imagery: NASA EOSDIS GIBS.}
 \label{fig:nares-comparison-late}
\end{figure}

\clearpage

\clearpage
\section*{Supplementary Information}
\setcounter{table}{0}
\renewcommand{\tablename}{Supplementary Table}
\renewcommand{\theHtable}{SI.\arabic{table}}
\newcounter{suppnote}

\refstepcounter{suppnote}\label{supp:strength}
\subsection{Supplementary Note 1: simulation inputs and provenance}
Supplementary Tables~\ref{tab:parameters} and~\ref{tab:experiments} describe
the common material inputs and the distinct geometry and forcing of the
three channel experiments and the 1.6-m regional experiment, including its
1,362-segment shoreline. All four use the same material parameters,
plane-stress bulk law and 0.25-s timestep (\nameref{sec:design}).
Source manifests retain the reference configurations, simulation identities
and full-precision endpoints used by the figures.
\begin{table}[H]
\centering\small
\caption{Common material and drag inputs for the three channel experiments and the
1.6-m Nares Strait experiment.
The illustrative prescribed-path fracture
examples have separate parameters listed in Methods.}
\label{tab:parameters}
\begin{tabularx}{\linewidth}{@{}l l >{\raggedright\arraybackslash}X@{}}
\toprule
Quantity & Value & Physical meaning\\
\midrule
$\rho_i,\rho_a,\rho_w$ & 900, 1.3, 1027 kg\,m$^{-3}$ & Reference ice, air and seawater densities\\
$E,\nu$ & $6\times10^8$ Pa, 0.33333 & Effective bulk elastic inputs for finite-strain plane stress\\
$E_f$ & $3\times10^8$ Pa & Effective flexural modulus\\
$\sigma_t$ & 10.8 kPa & Ice tensile strength\\
$\sigma_{t,c}$ & 12 kPa & Coastal-attachment tensile strength\\
$\sigma_f$ & 200 kPa & Flexural failure strength, independent of $\sigma_t$\\
$c_0$ & 10 kPa & Ice cohesion\\
$c_c$ & 12.5 kPa & Coastal-attachment cohesion\\
$\tan\phi$ & 0.45 & Ice internal friction; $\phi\simeq24.23^\circ$\\
$\tan\phi_c$ & 0.30 & Coastal-attachment friction; $\phi_c\simeq16.70^\circ$\\
$G_I,G_{I,c}$ & 1000 J\,m$^{-2}$ & Assigned mode-I fracture-energy inputs\\
$G_{II},G_{II,c}$ & 2000 J\,m$^{-2}$ & Assigned mode-II fracture-energy inputs\\
$C_a,C_w$ & 0.0012, 0.0055 & Air and water drag coefficients\\
$\mu_c,\mu_r,\mu_s$ & 0.30 & Ice-edge, rafting and shoreline friction\\
$\sigma_r,C_b,n_r$ & 30 kPa, 0.40, 0.21 & Ridge resistance, initiation factor and rubble porosity\\
\bottomrule
\end{tabularx}
\par\smallskip\footnotesize\raggedright
The dimensionless rate-damping input is $\delta_d=0.1$; its relation to the
dimensional, mesh-dependent coefficient $\eta_h$ is given in
Eq.~\eqref{eq:damping-scale}.
\end{table}

\begin{table}[H]\centering\small
\caption{Geometry, forcing and numerical settings of the channel and
Nares Strait experiments.}
\label{tab:experiments}
\begin{tabularx}{\linewidth}{@{}>{\raggedright\arraybackslash}p{29mm}
>{\raggedright\arraybackslash}X >{\raggedright\arraybackslash}X@{}}
\toprule
Setting & Channel & Nares Strait\\
\midrule
Geometry & 240-km channel; 40-km throat & Mapped coast and 28 June 2003 MODIS-derived front\\
Ice triangles & 13,662 & 19,020\\
Initial area & 20,800 km$^2$ & 28,813 km$^2$\\
Shoreline & Fixed banks; 268 segments and attached ice edges & 1,362 segments; 611 attached ice edges\\
Uniform thickness & 1, 2, 3 m & 1.6 m\\
Wind & Uniform southward ramp to 20 m\,s$^{-1}$ & CARRA-West, three-hour analyses\\
Air drag & Prescribed from wind velocity & Relative wind--ice velocity\\
Ocean & Resting ocean; drag retained & GLORYS12V1 + Arc2kmTM tides\\
Turning angles $(\theta_a,\theta_w)$ & $(0^\circ,0^\circ)$ & $(0^\circ,23^\circ)$\\
Coriolis & Disabled & Enabled\\
Sea-surface tilt & Disabled & Disabled\\
Grounding / thermal evolution & Disabled / omitted & Disabled / omitted\\
Initialization & Rest; no separate prelude & Rest; 1-h prelude at first weather record\\
Duration & 72 h: 36-h ramp and 36-h plateau & 145 h: 1-h startup and 144 h of weather\\
Equivalent element size / timestep & $\sim$1 km / 0.25 s & $\sim$1 km / 0.25 s\\
Bulk elastic reduction & Finite-strain plane stress & Finite-strain plane stress\\
Normal / tangential penalty inputs & 100 / 100 MPa & 100 / 100 MPa\\
Penetration-ratio diagnostic threshold & 0.01 & 0.01\\
Released-interface reference time & 0.4 s & 0.4 s\\
\bottomrule
\end{tabularx}
\par\smallskip\footnotesize\raggedright
The penalty inputs and released-interface reference time control numerical
regularization; the penetration threshold specifies the diagnostic trigger.
\end{table}

\refstepcounter{suppnote}\label{supp:notation}
\subsection{Supplementary Note 2: physical quantities and conventions}
\begin{table}[H]\centering\small
\caption{Principal quantities and conventions. Force resultants include
thickness; Cauchy stresses do not. The symbol $D$ is used for local horizontal
closure in the contact schematic and for water depth in the separate
grounding schematic; these are different quantities.}
\label{tab:notation}
\begin{tabularx}{\linewidth}{@{}l l >{\raggedright\arraybackslash}X@{}}
\toprule
Quantity & Units & Definition\\
\midrule
$h_0,h$ & m & Assigned initial and current elastic thickness; reduced fracture/contact laws use assigned thickness\\
$m_A$ & kg\,m$^{-2}$ & Ice mass per current horizontal area, $\rho_i h_0/J$\\
$J,J_3,\lambda_\perp$ & 1 & In-plane area ratio, volume ratio and transverse elastic stretch\\
$A_{e0},A_k$ & m$^2$ & Reference element area and summed reference fragment area\\
$\vect v,\vect U_a,\vect U_w$ & m\,s$^{-1}$ & Ice, wind and water velocities\\
$\vect\sigma$ & Pa & In-plane Cauchy stress tensor, tension positive\\
$\vect\sigma_e,\vect\sigma_v$ & Pa & Elastic and rate-dependent parts of $\vect\sigma$\\
$h\vect\sigma$ & N\,m$^{-1}$ & Thickness-integrated in-plane stress resultant, tension positive\\
$\sigma_1,\sigma_2$ & Pa & Displayed principal elastic Cauchy stresses, compression positive and ordered $\sigma_1\leq\sigma_2$\\
$\vect\tau_a,\vect\tau_w,\vect\tau_b$ & Pa & Surface air, water and basal tractions\\
$\vect\tau_a^0,\vect\tau_w^0$ & Pa & Prescribed drag loads per reference horizontal area\\
$q,T_n,Q_n$ & N\,m$^{-1}$ & Contact/shoreline forces per unit contact length\\
$\sigma_t,c_0,\sigma_r$ & Pa & Tensile strength, cohesion and nominal ridge process stress\\
$\sigma_f$ & Pa & Flexural failure strength\\
$G_I,G_{II}$ & J\,m$^{-2}$ & Assigned pure-mode fracture energies per crack area\\
$hG_I,hG_{II}$ & J\,m$^{-1}$ & Through-thickness fracture work per in-plane crack length\\
$D_f$ & N\,m & Flexural rigidity\\
$\eta_h$ & N\,s\,m$^{-1}$ & Thickness-integrated rate-dissipation coefficient; $\eta_h/h$ has units Pa\,s\\
$\delta_d$ & 1 & Dimensionless rate-damping input; see Eq.~\eqref{eq:damping-scale}\\
$A_r,A_{\mathrm{ridge}}$ & m$^2$ & Current raft overlap and irreversibly ridge-consumed area\\
$V_{\mathrm{ice,ridge}}$ & m$^3$ & Material ice volume classified as ridge ice\\
$V_{\mathrm{bulk,ridge}}$ & m$^3$ & Porous ridge volume, including voids\\
$p_b$ & Pa & Bed support pressure in wet shallows\\
\bottomrule
\end{tabularx}
\end{table}

Fracture maps share a single convention: black marks original boundaries and
fully broken fracture faces, whether open or closed. Partially softened
interfaces are omitted. Fragment statistics use connected components after
removing fully broken interfaces. The area of a component is the sum of its
reference element areas, including attached remnants. The area-weighted
cumulative distribution and number-weighted differential distribution
therefore describe different aspects of the same partition. For the latter,
20 shared logarithmic diameter bins span 1--200 km; dividing each bin count
by the total component count and the bin width gives a probability density
per kilometre. Its integral over all bins is one.
The one-element equivalent diameters in the channel mesh span 1.07--1.82 km.

The 48.024-h channel stress axes are computed from single-precision
saved displacements, whereas the final fields use full-precision states.
Orientation thresholds select compressive, anisotropic stress states.

\clearpage
\setcounter{figure}{0}
\renewcommand{\figurename}{Supplementary Fig.}
\renewcommand{\theHfigure}{SI.\arabic{figure}}
\begin{figure}[p]
 \centering
 \includegraphics[clip,width=\linewidth,page=18]{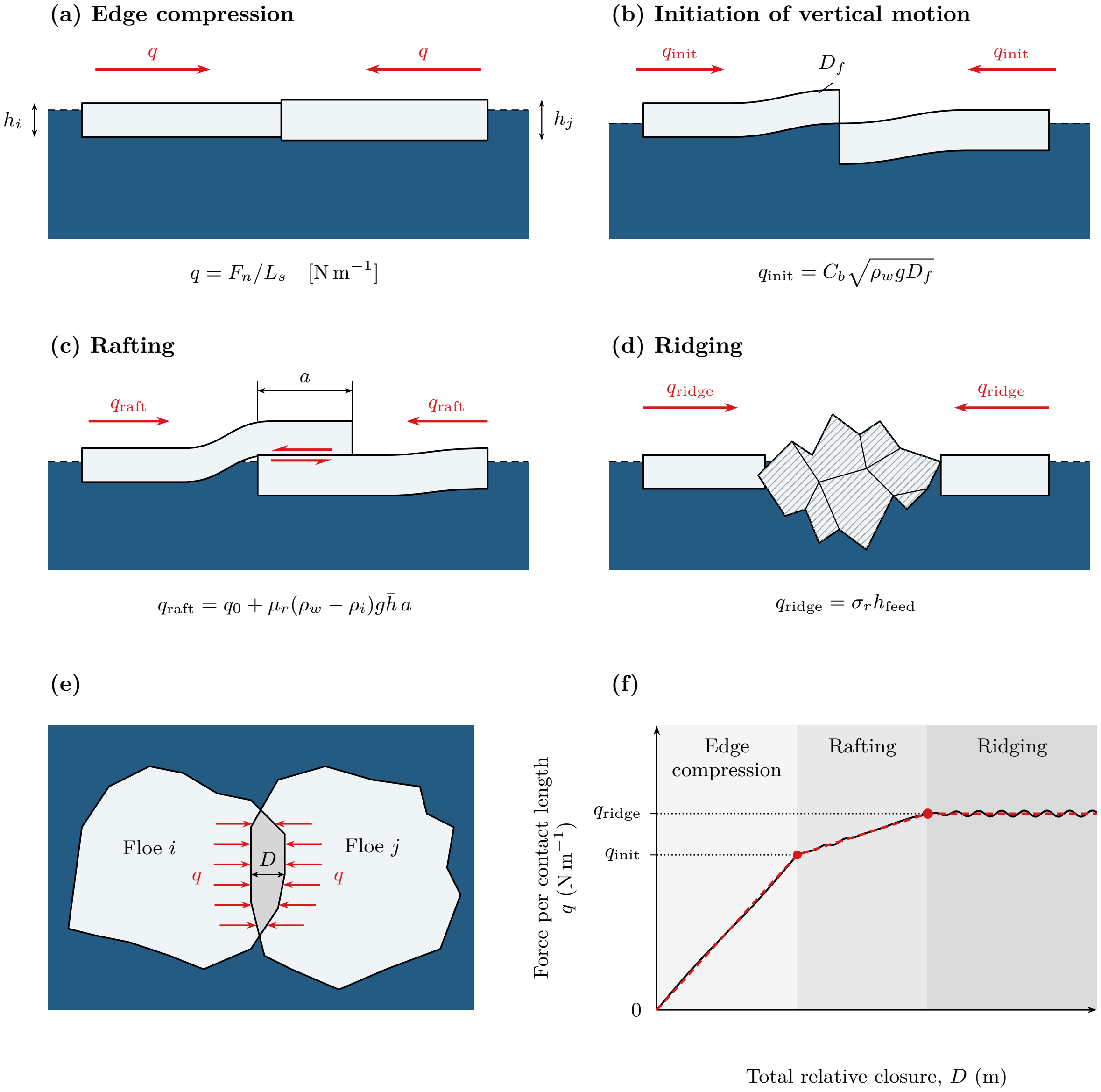}
 \caption{Physical interpretation of the reduced rafting and ridging laws.
 (a) Edge compression, with $q=F_n/L_s$ the force per contact length.
 (b) Flexural initiation against buoyancy.
 (c) Advancing rafting over overlap $a=A_r/L_s$, resisted by front creation
 and sliding friction. (d) Ridge growth through failure and rubble
 rearrangement.
 (e) Plan view of two irregular floes with a small overlap. The local normal
 closure is $D$; distributed $q$ arrows act into each overlapping edge
 and show the transmitted force per contact length.
 (f) Load--closure schematic with shaded phases. Dashed red shows the reduced-model idealisation,
 switching to constant $q_{\mathrm{ridge}}$ at the marked resistance crossing
 when failure permits ridging. Solid black shows a qualitative reference
 with slight loading fluctuations and oscillations about the steady ridge
 level.}
 \label{fig:vertical-redistribution}
\end{figure}

\end{document}